\documentclass{nature}
\usepackage[T1]{fontenc}
\usepackage{float}
\usepackage{graphicx}
\usepackage{pdflscape}
\usepackage{hyperref}
\usepackage{pgf,pgffor}
\usepackage{textcomp}
\usepackage{threeparttable} 
\usepackage{xcolor}
\usepackage{ulem}
\usepackage{lineno}
\usepackage{caption}
\usepackage[caption = false]{subfig}
\usepackage{academicons}
\usepackage{pifont}
\usepackage{longtable}
\usepackage{amssymb}
\usepackage{amsmath}
\usepackage{cleveref}
\usepackage{marvosym}
\definecolor{orcidlogocol}{HTML}{A6CE39}
\usepackage[symbol]{footmisc}

\usepackage[resetlabels]{multibib}
\newcites{methods}{ }
\usepackage{rotating}

\makeatletter

\let\saved@includegraphics\includegraphics
\AtBeginDocument{\let\includegraphics\saved@includegraphics}
\renewenvironment*{figure}{\@float{figure}}{\end@float}
\makeatother

\newcommand{\FIG}[1] {Figure~\ref{#1}}

\newcommand{\EXTTAB}[1] {Table~\ref{#1}}
\newcommand{\EXTFIG}[1] {Figure~\ref{#1}}

\newcommand{\AFF}[1]{$^{\foreach\d[count=\ni]in{#1}{\ifnum\ni=1\ref{\d}\else,\ref{\d}\fi}}$}

\makeatletter

\definecolor{dkblue}{RGB}{54, 86, 169}

\usepackage{ulem}

\title{Quasi-periodic narrow bright subpulses from a Long-Period Transient J163430+445010}

\author{
    D.~J. Zhou\AFF{aff:NAOC,aff:SKLRAT} \href{https://orcid.org/0000-0002-6423-6106}{\includegraphics[scale=0.08]{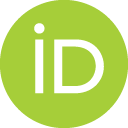}},
    Y.~H. Qu\AFF{aff:UP} \href{https://orcid.org/0000-0003-4721-4869}{\includegraphics[scale=0.08]{ORCIDiD.png}},
    H. Xu \AFF{aff:NAOC,aff:SKLRAT} \href{https://orcid.org/0000-0002-5031-8098}{\includegraphics[scale=0.08]{ORCIDiD.png}}, 
    S.~Q. Zhao \AFF{aff:GZHU} \href{https://orcid.org/0009-0006-1500-441X}{\includegraphics[scale=0.08]{ORCIDiD.png}}, 
    Y.~K. Zhang \AFF{aff:NAOC} \href{https://orcid.org/0000-0002-8744-3546}{\includegraphics[scale=0.08]{ORCIDiD.png}},
    J.~R. Niu \AFF{aff:HKU1,aff:HKU2} \href{https://orcid.org/0000-0001-8065-4191}{\includegraphics[scale=0.08]{ORCIDiD.png}}, 
    J.~L. Han\AFF{aff:NAOC,aff:UCAS,aff:SKLRAT} \href{https://orcid.org/0000-0002-9274-3092}{\includegraphics[scale=0.08]{ORCIDiD.png}}\textsuperscript{\Letter}, 
    B. Zhang\AFF{aff:HKU1,aff:HKU2} \href{https://orcid.org/0000-0002-9725-2524}{\includegraphics[scale=0.08]{ORCIDiD.png}}\textsuperscript{\Letter}, 
    W.~W. Zhu \AFF{aff:NAOC,aff:SKLRAT} \href{https://orcid.org/0000-0001-5105-4058}{\includegraphics[scale=0.08]{ORCIDiD.png}}\textsuperscript{\Letter}, 
    R. Luo \AFF{aff:GZHU} \href{https://orcid.org/0000-0002-4300-121X}{\includegraphics[scale=0.08]{ORCIDiD.png}}, 
    N.~N. Cai \AFF{aff:NAOC} \href{https://orcid.org/0000-0002-5915-5539}{\includegraphics[scale=0.08]{ORCIDiD.png}}, 
    Z.~L. Yang \AFF{aff:NAOC,aff:SKLRAT} \href{https://orcid.org/0009-0009-6590-1540}{\includegraphics[scale=0.08]{ORCIDiD.png}}, 
    J. Xu \AFF{aff:NAOC,aff:SKLRAT}, 
    T. Wang \AFF{aff:NAOC} \href{https://orcid.org/0000-0002-0786-7307}{\includegraphics[scale=0.08]{ORCIDiD.png}}, 
    F.~Y. Wang \AFF{aff:NJU,aff:KLMAANU} \href{https://orcid.org/0000-0003-4157-7714}{\includegraphics[scale=0.08]{ORCIDiD.png}}, 
    W.~Y Wang \AFF{aff:UCAS} \href{https://orcid.org/0000-0001-9036-8543}{\includegraphics[scale=0.08]{ORCIDiD.png}}, 
    Q. Wu \AFF{aff:ICRAR-CUB} \href{https://orcid.org/0000-0001-6021-5933}{\includegraphics[scale=0.08]{ORCIDiD.png}}, 
    Y. Feng \AFF{aff:RCACZLHZ,aff:IASPZUHZ} \href{https://orcid.org/0000-0002-0475-7479}{\includegraphics[scale=0.08]{ORCIDiD.png}},
    D. Li \AFF{aff:QHU1,aff:SKLRAT} \href{https://orcid.org/0000-0003-3010-7661}{\includegraphics[scale=0.08]{ORCIDiD.png}}, 
    Y. Li \AFF{aff:PMO} \href{https://orcid.org/0000-0001-5931-2381}{\includegraphics[scale=0.08]{ORCIDiD.png}},
    X.~H. Liu \AFF{aff:NAOC,aff:UCAS} \href{https://orcid.org/0000-0002-2552-7277}{\includegraphics[scale=0.08]{ORCIDiD.png}},
    C. Wang\AFF{aff:NAOC,aff:UCAS,aff:SKLRAT} \href{https://orcid.org/0009-0004-3433-2027}{\includegraphics[scale=0.08]{ORCIDiD.png}},
    P. Wang \AFF{aff:NAOC,aff:SKLRAT,aff:IFAABNU} \href{https://orcid.org/0000-0002-3386-7159}{\includegraphics[scale=0.08]{ORCIDiD.png}},
    W. Yu \AFF{aff:SAO} \href{https://orcid.org/0000-0002-3844-9677}{\includegraphics[scale=0.08]{ORCIDiD.png}},
    S.~B. Zhang \AFF{aff:PMO} \href{https://orcid.org/0000-0003-2366-219X}{\includegraphics[scale=0.08]{ORCIDiD.png}},
    Y.~C. Zou \AFF{aff:HZUST} \href{https://orcid.org/0000-0002-5400-3261}{\includegraphics[scale=0.08]{ORCIDiD.png}},
    J.~H. Fang \AFF{aff:RCACZLHZ} \href{https://orcid.org/0000-0001-9956-6298} {\includegraphics[scale=0.08]{ORCIDiD.png}},
    J.~Y. Xu \AFF{aff:RCACZLHZ} \href{https://orcid.org/0000-0002-9579-6739} {\includegraphics[scale=0.08]{ORCIDiD.png}},
    C.~Y. Xu \AFF{aff:RCACZLHZ} \href{https://orcid.org/0000-0002-9579-6739} {\includegraphics[scale=0.08]{ORCIDiD.png}},
    D.~K. Zhou \AFF{aff:RCACZLHZ} \href{https://orcid.org/0000-0002-7420-9988} {\includegraphics[scale=0.08]{ORCIDiD.png}}
}
\makeatletter
\def\thanks#1{\protected@xdef\@thanks{\@thanks
        \protect\footnotetext{#1}}}
\makeatother

\begin{document}
\maketitle

\begin{affiliations}\begin{footnotesize}    
\item  National Astronomical Observatories, Chinese Academy of Sciences, Beijing 100101, China \label{aff:NAOC}
\item State Key Laboratory of Radio Astronomy and Technology, National Astronomical Observatories, Chinese Academy of Sciences, Beijing 100101, China \label{aff:SKLRAT}
\item  Department of Physics, University of Helsinki, P.O. Box 64, University of Helsinki, FI-00014, Finland \label{aff:UP}
\item  Department of Astronomy, School of Physics and Materials Science, Guangzhou University, Guangzhou 510006, China \label{aff:GZHU}
\item  The Hong Kong Institute for Astronomy and Astrophysics, The University of Hong Kong, Pokfulam Road, Hong Kong, China \label{aff:HKU1}
\item  Department of Physics, University of Hong Kong, Pokfulam Road, Hong Kong, China \label{aff:HKU2}
\item  School of Astronomy and Space Sciences, University of Chinese Academy of Sciences, Beijing 100049, China \label{aff:UCAS}
\item  School of Astronomy and Space Science, Nanjing University, Nanjing 210023, China \label{aff:NJU}
\item  Key Laboratory of Modern Astronomy and Astrophysics, Nanjing University, Nanjing 210093, China \label{aff:KLMAANU}
\item  International Centre for Radio Astronomy Research, Curtin University, Bentley, WA, Australia \label{aff:ICRAR-CUB}
\item  Research Center for Computational Earth and Space Science, Zhejiang Laboratory, Hangzhou 311100, China \label{aff:RCACZLHZ}
\item  Institute for Astronomy, School of Physics, Zhejiang University, Hangzhou 310027, China \label{aff:IASPZUHZ}
\item  New Cornerstone Science Laboratory, Department of Astronomy, Tsinghua University, Beijing 100084, China \label{aff:QHU1}
\item  Purple Mountain Observatory, Chinese Academy of Sciences, Nanjing 210023, China \label{aff:PMO}
\item  Institute for Frontiers in Astronomy and Astrophysics, Beijing Normal University, Beijing 102206, China \label{aff:IFAABNU}
\item Shanghai Astronomical Observatory, Chinese Academy of Sciences, Shanghai 200030, China \label{aff:SAO}
\item School of Physics, Huazhong University of Science and Technology, Wuhan, 430074. China \label{aff:HZUST}
\end{footnotesize}
\end{affiliations}



\begin{abstract}
Long-period radio transients (LPTs) are Galactic sources radiating bright, highly polarised radio pulses with periods from minutes to hours. 
It remains unclear whether coherent radio emission 
can be produced by slowly rotating, isolated neutron stars, magnetized white dwarfs, or binaries.
Sensitive radio observations with high time resolution can 
provide crucial hints to this fundamental question. Here we report the high-time-resolution observations of  J163430+445010 using the Five-hundred-meter Aperture Spherical radio Telescope (FAST) with 49.152~$\mu$s sampling. We detect twenty pulses over $\simeq10$~h of observations. 
These pulses are resolved into numerous substructures, including narrow quasi-periodic subpulses with brightness temperatures up to $\sim10^{26}$~K,
comparable to those of radio pulsars.  
Phase-coherent timing of pulses detected by FAST and other telescopes yields a negative period derivative, likely caused by either accretion or orbital acceleration in a binary system with a long orbital period.  
These FAST results favor a neutron-star magnetospheric origin for this LPT radio emission. 
\end{abstract}

\vspace{0.5cm}



Long-period radio transients (LPTs) form a small but rapidly growing class of Galactic coherent radio emitters whose bright, highly polarised pulses repeat on timescales of minutes to hours\cite{ReaN2026JHEAp..5200566R, MurphyKaplan2026PASA...43....6M}. Previously, their inferred brightness temperatures required a coherent radio emission mechanism\cite{Readhead1994ApJ...426...51R}, though the degree of coherence was considered less extreme than that of radio pulsars. Proposed source models range from slowly rotating, highly magnetized neutron stars (NSs), such as isolated, magnetar-like objects spun down by supernova fallback accretion \cite{Hurley-Walker2022Natur.601..526H, Ronchi2022ApJ...934..184R, Beniamini2023MNRAS.520.1872B, Fan2024ApJ...967...24F, LiD2026SciBu..71.3609L, KwongMori2026arXiv} or young NSs whose spin is modified through interaction with a companion \cite{Cary2026ApJ...996..141C, Mao2025ApJ...988L..11M}, or magnetised white dwarfs (WDs), either in binary systems with low-mass companions \cite{Hurley-Walker2024ApJ...976L..21H, Anumarlapudi2025MNRAS.542.1208A, deRuiter2025NatAs...9..672D, QuZhang2025ApJ...981...34Q, Rose2026NatAs, Yang2026ApJ...997..124Y} or as isolated ``WD pulsars'' \cite{ZhangGil2005ApJL..631L.143Z, Katz2022ApSS..367..108K, Qu&Zhang2026}. More exotic scenarios, such as strange dwarfs, primordial black holes, or black-hole accretion jets, have also been proposed \cite{ZhouX2025ApJ...986...98Z, Baumgarte2024PhRvD.109f3004B, Nathanail2025AandA704A123N}. 
Three LPTs have been identified with WD binaries: two detached systems (ILT~J1101+5521 and GLEAM-X~J0704$-$37), whose orbital periods have been measured through optical radial velocities \cite{deRuiter2025NatAs...9..672D, Hurley-Walker2024ApJ...976L..21H, Rodriguez2025AandA695L8R}, and recently, the accreting WD binary ASKAP~J174508.9$-$505149, which shows orbitally modulated radio and X-ray emission \cite{Rose2026NatAs}. A census continues to expand with new discoveries such as the 36-min transient ASKAP~J142431.2$-$612611 \cite{Pritchard2026PASA...43...83P}. Other members display properties naturally associated with NS magnetospheres --- interpulses \cite{Lee2025NatAs...9..393L}, glitch-like timing irregularities \cite{DongF2025ApJ...990L..49D}, pulsar-like polarization-angle behaviour \cite{Dobie2024MNRAS.535..909D}, and correlated X-ray activity \cite{WangZ2025Natur}, while deep optical and near-infrared searches for counterparts of the apparently isolated LPTs have so far yielded only upper limits \cite{Lyman2025MNRAS.538..925L, Pelisoli2025MNRAS.544L..76P}. A fundamental limitation of previous studies has been time resolution: LPT pulses have almost exclusively been resolved on sub-second to second timescales by wide-field surveys \cite{Hurley-Walker2022Natur.601..526H, Hurley-Walker2023Natur.619..487H, Caleb2024NatAs...8.1159C, Lee2025NatAs...9..393L}, so the intrinsic emission structure, which most directly discriminates between a NS and a WD engine, has remained unexplored.

\begin{figure*}[t!]
\centering
\includegraphics[width=0.55\textwidth]{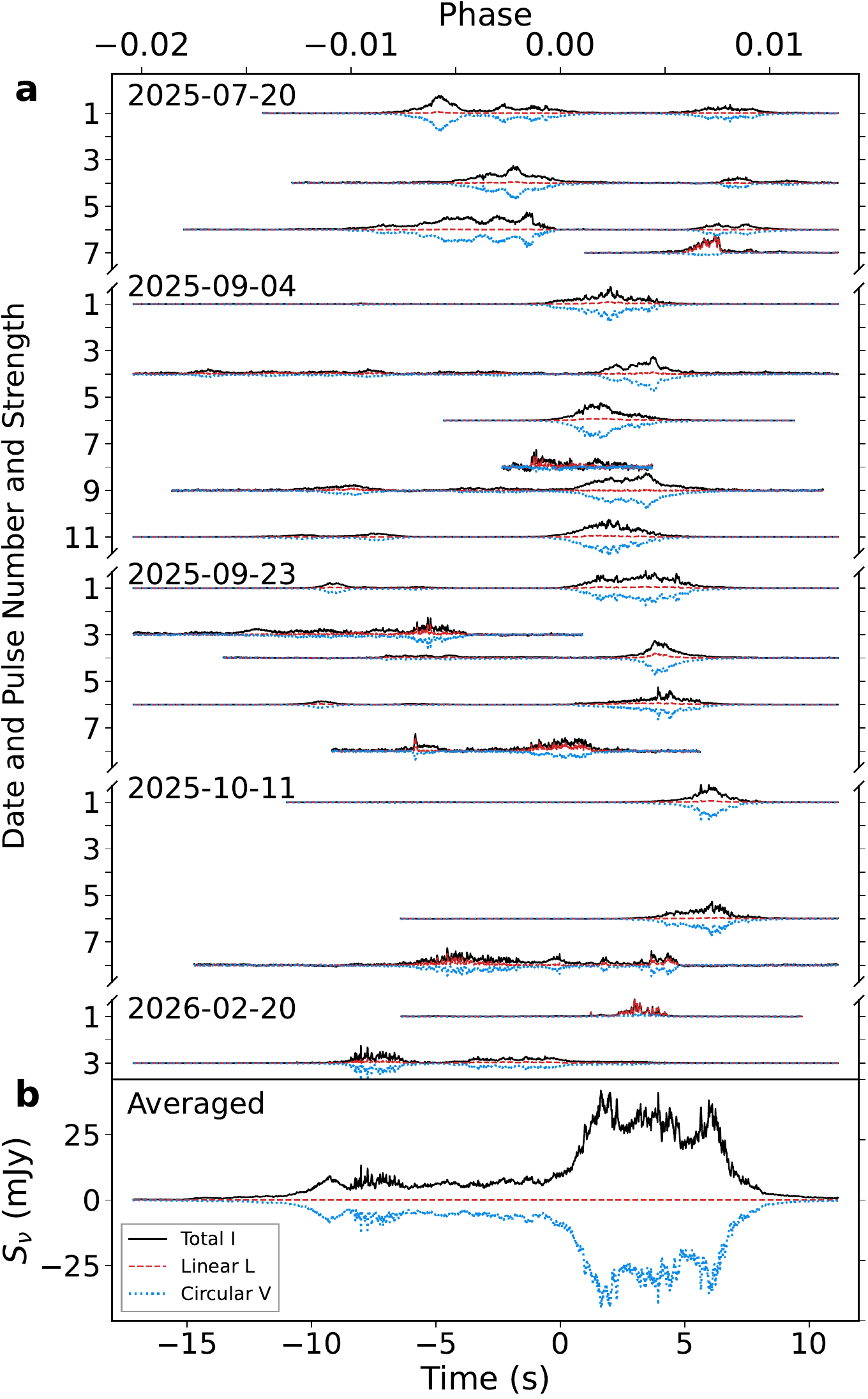}
\caption{\footnotesize {\bf Pulse stacks and averaged polarization profiles of J1634 across the five FAST observation sessions.} The data were downsampled by a factor of 256, yielding an effective sampling time of $\sim12.58$~ms for these profiles. {\bf (a)} Pulse stack of the individual pulses with the most recent session at the top and the indicated observation date. {\bf (b)} Average polarization profiles. We show only a narrow on-pulse window ($\pm0.015$ in phase for a period of 841.245942~s) to highlight the pulse morphology. The time is referenced to the zero phase from the timing solution. The total intensity (black solid), linearly polarized intensity (red dashed), and circularly polarized intensity (blue dotted) profiles are overlaid. Each pulse profile is normalized to the peak of its total intensity.}
\label{fig:pulsestack}
\end{figure*}

\begin{figure}[t!]
\centering
\includegraphics[width=0.9\textwidth]{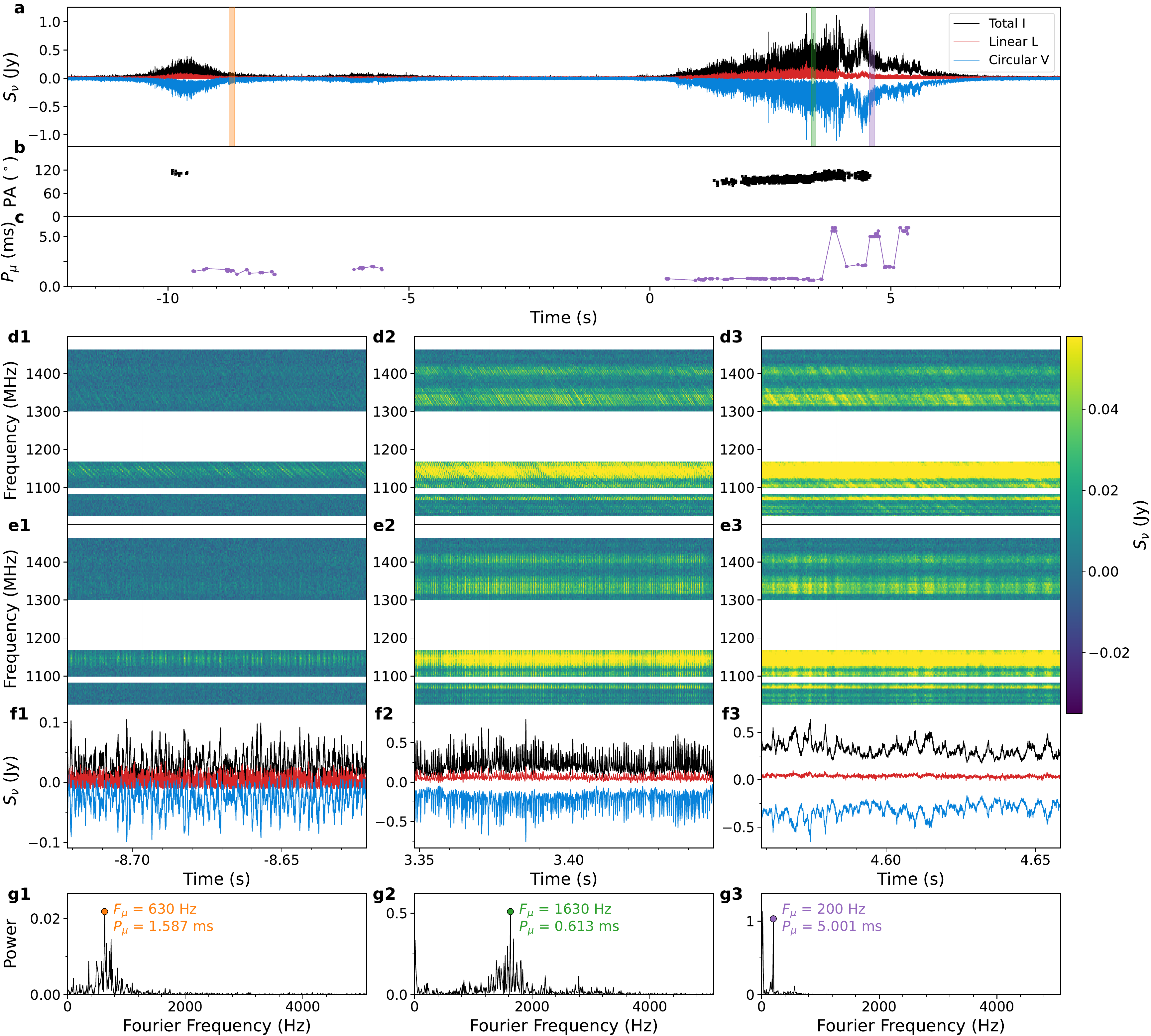}
\caption{\footnotesize
{\bf Details of a J1634 pulse at the time resolution of $49.152~\mu$s observed on 2025 September 23 with three kinds of QPOs.}
Subpanel (\textbf{a}): Dedispersed pulse profiles (DM=25.11 pc~cm$^{-3}$) for the total intensity (black), linearly polarized intensity (red), and circularly polarized intensity (blue) along the pulse phase referenced to the zero phase of the timing solution. The orange, green, and purple shaded phase ranges mark the three different QPOs.
Subpanel (\textbf{b}): Polarization angles (PA) for phase bins with linearly polarized intensity greater than 10$\sigma_L$, where $\sigma_L$ is calculated from the off-pulse phases. Subpanel (\textbf{c}): Quasi-periods of subpulse structures obtained from a sliding-window Fourier analysis. Zoomed views of dynamic spectra (waterfall plots) for the original data for the three phase ranges are presented in Subpanels (\textbf{d1-d2-d3}), and dedispersed data in Subpanels (\textbf{e1-e2-e3}). Zoomed-in views of the polarization profiles of the three phase ranges are presented in Subpanels (\textbf{f1-f2-f3}), which have different QPO periods obtained from Fourier power spectra shown in the Subpanels (\textbf{g1-g2-g3}) with marked peak frequencies ($F_\mu$) and the corresponding quasi-periods ($P_\mu$). 
}
\label{fig:Examp-subpulse}
\end{figure}

\section*{FAST Observations of LPT J163430+445010}


LPT J163430+445010 (hereafter J1634) was independently discovered by CHIME\cite{DongF2025ApJ...988L..29D} and LOFAR\cite{BlootS2025AandA699A341B}. It radiates pulses with a period of $\sim$841~s. We observed J1634 using the Five-hundred-meter Aperture Spherical radio Telescope \cite{Nan2006ScChG} between July 2025 and February 2026 with the 19-beam L-band receiver \cite{JiangP2020RAA....20...64J} at a center frequency of 1.25 GHz and bandwidth of 500 MHz. The polarization data from 4096 channels were sampled and stored with a time resolution of 49.152~$\mu$s. From the five observing sessions, in total $\sim$10~h on source, we detected 20 bright pulses (Figure \ref{fig:pulsestack}), not every 841~s, which may mimic nulling-like behavior of radio pulsars \cite{Backer1970Natur.228...42B}. 
After polarization calibration, we measured the polarization properties of these pulses (Figure~\ref{fig:pulsestack} and Figure~\ref{fig:eachpulse}). We found that 15 of 20 pulses are strongly circularly polarized ($|V|/I > 50\%$) and that the linear polarization percentage ($L/I$) is inversely correlated with the circular polarization percentage (\EXTTAB{tab:pulsepara}). The two highly polarized pulses ($L/I > 50\%$) have very low circular-polarized emission.

\begin{figure}[bt]
\centering
\includegraphics[width=0.7\textwidth]{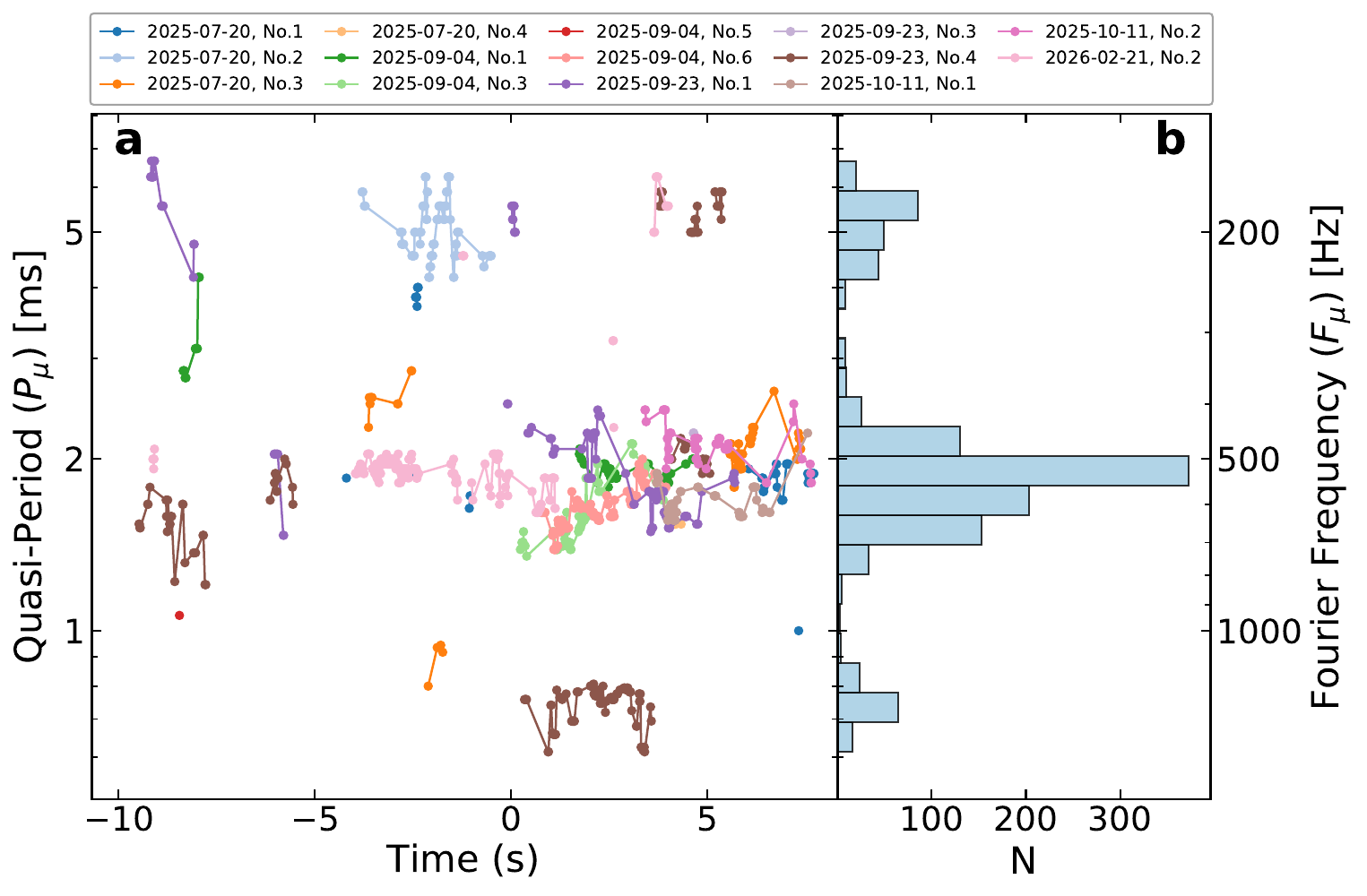}
\caption{\footnotesize
    \textbf{Distribution of quasi-periods of the subpulses of J1634.}
    Subpanel ({\bf a}): Measured quasi-periods of subpulses (in ms) versus pulse phase (time referenced to the timing pulse center, in seconds) for all FAST-detected pulses. Dots with various colors represent data from different pulses. Subpanel ({\bf b}): The number distribution of the quasi-periods, showing three different clusters.
}
\label{fig:AllQPO}
\end{figure}

\section*{Quasi-Periodic Subpulses}

We performed a sliding-window search for quasi-periodic oscillations (QPOs) in the radio sub-pulses within all 20 single pulses of J1634. We obtained the total-intensity time series from the original time-resolution data (49.152~{\textmu}s). We advance a 100~ms moving window in 10~ms steps across the pulse. If the total-intensity signal-to-noise ratio (S/N) within the 100-ms window had a dynamic range of at least 20, we compute the Fourier power spectrum after subtracting the local mean.  
We identified the highest spectral peaks in the frequency range 100~Hz to 4000~Hz, potentially corresponding to quasi-periodic subpulses, and the significance of the peak is defined by its signal-to-noise ratio ($\rm{S/N_{\rm \mu}}$), determined by comparing the peak power to the local noise background of the power spectrum. 
We retained only time segments with $\rm S/N_{\rm \mu} > 10$ for further analysis. The quasi-periodicities were further verified by a prominent maximum in the autocorrelation function (ACF) and manual inspection. 
These procedures finally yielded 1254 valid segments with significant quasi-periodicities. We plot the distribution of quasi-periodicities against pulse phase in \EXTFIG{fig:AllQPO}.
The quasi-periods of the subpulses of J1634 are clustered around three main peaks, at approximately $0.75~\rm{ms}$, $1.8~\rm{ms}$, and $5.2~\rm{ms}$. The quasi-periodic subpulses appear in various phase ranges from pulse to pulse. 
Such diverse quasi-periods are a feature of quasi-periodic microstructure detected from radio pulsars\cite{Kramer2024NatAs...8..230K}.


\begin{figure}[t]
\centering
\includegraphics[width=0.8\textwidth]{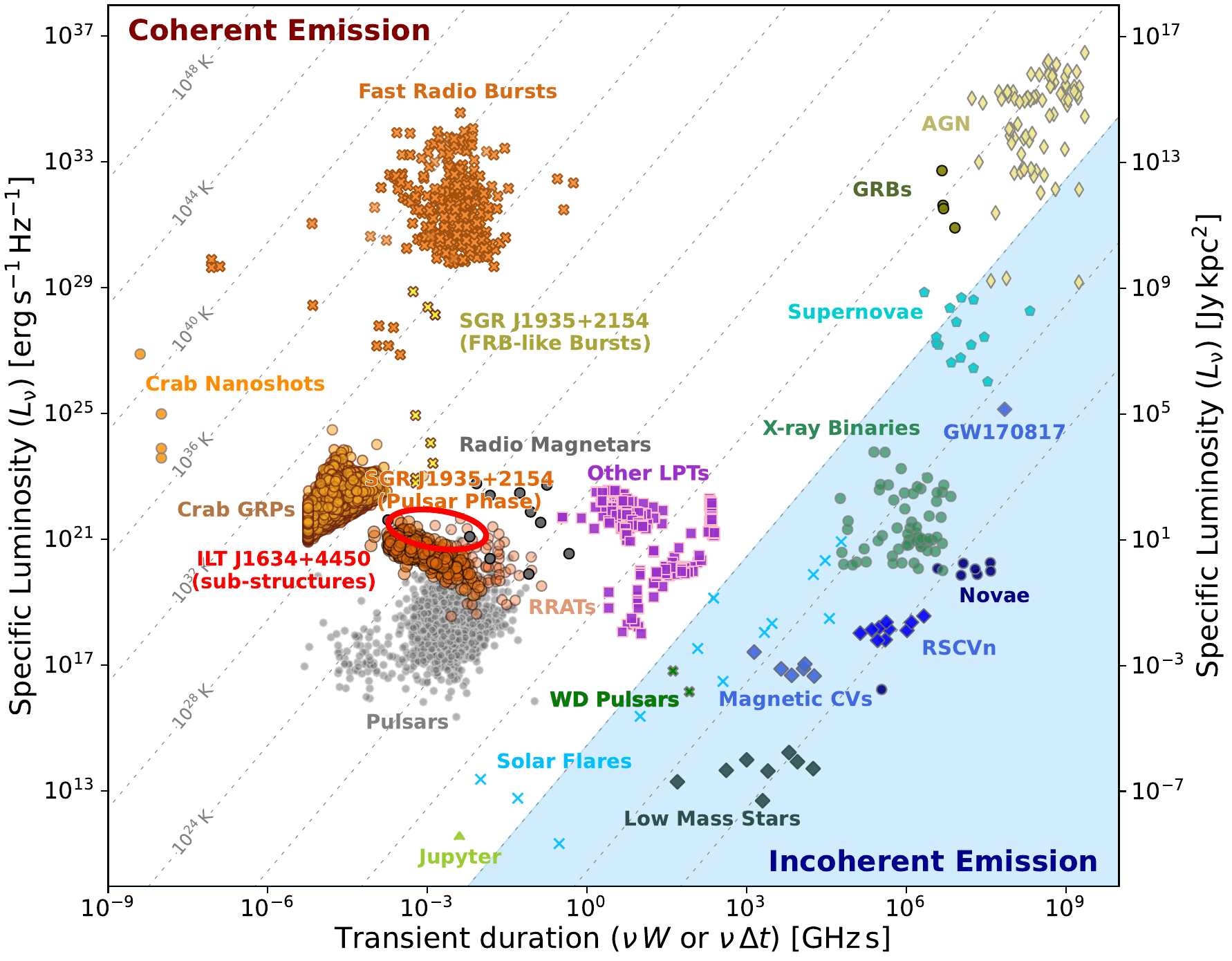}
\caption{\footnotesize 
{\bf Distribution of transient duration and specific luminosity for all transient sources.}
The red ellipse indicates the data region for J1634 subpulses centered at $\log_{10}(\nu W/{\rm GHz~s}) = -2.81 \pm 0.92$ and $\log_{10}(L_\nu/{\rm erg~s^{-1}~Hz^{-1}}) = 21.30 \pm 0.64$, with the luminosities overlapping with single pulses of highly magnetized young pulsars. The data points for SGR J1935+2154 come from Ref.\cite{ZhuWW2023SciA....9F6198Z}, and the other data points come from Ref.\cite{ReaN2026JHEAp..5200566R}. The radio emission from sources in the upper-left region should come from coherent processes, while that from sources in the lower-right should come from incoherent processes.
}
\label{fig:nuW-vs-Lnu}
\end{figure}


\section*{Bright subpulses and high brightness temperature} 

At native time resolution, these pulses resolve into a rich ensemble of bright subpulses or substructures (\FIG{fig:Examp-subpulse}).
The fitted minimum characteristic sub-pulse duration 
$\Delta t$, is $\sim0.12$~ms.
In general, the variability timescale of any emission sources constrains the engine's characteristic size to $R\lesssim c\Delta t$. The very short timescales of J1634 sub-pulses also directly constrain the physical scale of the radio-emitting region, which is $R \lesssim c~\Delta t \sim 3.6\times10^{6}$~cm for the narrowest subpulses of $\Delta t\sim0.12$~ms detected by FAST, comparable to a few neutron star radii ($\sim10^{6}$~cm) and much smaller than a white dwarf radius ($\sim10^{8}$--$10^{9}$~cm).

The small inferred emission scale, together with the observed flux density, leads to extreme brightness temperatures. 
The inferred brightness temperatures for these subpulses, $T_{\rm B}$, are in the range of about $10^{23} \sim 10^{26}$~K at 1.25~GHz (see Methods and Figure~\ref{fig:dis4subpulse}), greatly exceeding the $\sim10^{12} \ \rm  K$ upper limit for incoherent emission, and hence are strong evidence for the coherent nature of the radio emission. 
They exceed by two to eight orders of magnitude the brightness temperatures inferred for all other LPTs, which range from $\gtrsim10^{14}$~K (GLEAM-X~J1627$-$5235 \cite{Hurley-Walker2022Natur.601..526H}) to $\sim10^{20}$~K (ASKAP~J1839$-$0756 \cite{Lee2025NatAs...9..393L}), and they are orders of magnitude above the values inferred for the radio-emitting WD binaries AR~Sco and J191213.72$-$441045.1 \cite{DongF2025ApJ...988L..29D,Marsh2016Natur.537..374M,Pelisoli2023NatAs...7..931P}.  
At a fiducial distance of $D \sim 2.5$~kpc, these subpulses have specific luminosities of around $10^{21}$~ergs$^{-1}$Hz$^{-1}$. 
These values overlap the single-pulse regime of bright radio pulsars and magnetars, and are substantially brighter, at comparable temporal scales, than the radio pulses reported from known WD pulsar systems in the duration--luminosity plane (\FIG{fig:nuW-vs-Lnu}). 
Therefore, the extremely high brightness temperatures favor a compact magnetospheric origin for the coherent radio emission.

\section*{Timing constrains the engine}

Using the times of arrival (TOAs) of the pulses detected by FAST, together with those from previously published LOFAR, CHIME, GBT, and VLA measurements, we obtain timing solutions (see Table~\ref{tab:timingresults}). The J1634 has a period of \(P=841.245942(12)~\rm{s}\) at MJD 60366 and \(\dot P=-8.29(19)\times10^{-12}~\rm{s}~\rm{s}^{-1}\).
The negative sign of \(\dot P\) indicates an apparent acceleration of the period. If the period is the stellar spin, the required torque is
\begin{equation}
N_{\rm req}=\frac{2\pi I|\dot P|}{P^2}
        \simeq7.1\times10^{28}\left(\frac{I}{10^{45}~\rm{g~cm^2}}\right)
        \rm{dyn~cm}.
\end{equation}
For a magnetized NS, the accretion torque can reach this value at a mass-transfer rate of order $10^{-15}~M_\odot~\rm{yr}^{-1}$ for the typical parameters\cite{Qu&Zhang2026} (see Methods), corresponding to an accretion luminosity of only $\simeq3.1\times10^{30}$~erg~s$^{-1}$ on the 0.5-7 keV, compatible with the existing X-ray limits for J1634 
\cite{NgMason2025ATel17474....1N}.
If the 841~s period were the intrinsic spin period of a magnetized WD, accretion-driven spin-up requires that the magnetospheric radius does not exceed the corotation radius. 
For typical WD parameters, the mass-transfer rate must increase rapidly with magnetic field strength, so that the associated accretion luminosity becomes large, inconsistent with the existing X-ray limits \cite{NgMason2025ATel17474....1N}. 

An observed period derivative can include a contribution from orbital acceleration, and the whole measured $\dot P$ could correspond to a line-of-sight acceleration $a_{\rm obs}=-\dot Pc/P=2.85(11)\times10^{-6}~\rm{m~s^{-2}}$.
Only a long-period binary can host such an acceleration without changing the intrinsic spin. For a circular orbit observed near the phase for the maximum line-of-sight acceleration, a projected semi-major axis should be $x\geq x_{\min}=1.80~(P_{\rm orb}/1000~{\rm d})^2~{\rm lt~s}$, which can translate into a minimum companion mass $M_{\rm c,min}$ through the binary mass function for a given orbital period and inclination (see Methods). If $P_{\rm orb}=30000$~d, for example, $M_{\rm c,min}\simeq0.25~M_\odot$ for an edge-on orbit, and it increases to $2.02~M_\odot$ for an orbit with $\sin i=0.2$. Independently, the post-fit timing residuals could impose an upper bound $M_{\rm c,max}$, because the constant, linear and quadratic terms of a long-period orbital signal are absorbed into the fitted phase, spin frequency and $\dot f$, leaving only the higher-order curvature as an observable signature. Over the timing baseline of about 3000~d, any trial orbital solutions that would raise the timing residual above 
4.72~s are excluded. The companion masses that can simultaneously account for the measured negative $\dot P$ and remain compatible with the current timing precision therefore span $M_{\rm c,min}\leq M_{\rm c}\leq M_{\rm c,max}$ (\EXTFIG{fig:PorbMc}). 


\section*{Conclusions}

High-time-resolution FAST observations revealed coherent components on a $\sim0.12$-ms scale and imply brightness temperatures up to $T_B\simeq7.4\times10^{26} \ \rm K$, indicating an extremely compact, highly coherent emission region. 
So many subpulses exhibit variable quasi-periodic microstructure, 
a phenomenology established for the NS magnetospheres. 
In addition, the negative $\dot P$ provides a dynamical constraint for 
the NS spin-up due to weak accretion or due to long-period orbital acceleration.  
Taken together, the FAST observations  
suggest that a neutron-star magnetosphere is the central engine of the coherent radio emission.

\clearpage

\setcounter{table}{0}
\setcounter{figure}{0}
\setcounter{section}{0}
\renewcommand\thefigure{S\arabic{figure}}
\renewcommand\thetable{S\arabic{table}}
\renewcommand\thesection{Sect. S\arabic{section}}


\section*{Methods}

\section{FAST Observations and Pulse Polarization Properties}  

We observed the long-period transient  J1634  by FAST \cite{Nan2006ScChG} in the \texttt{Tracking} mode using the 19-beam L-band receiver \cite{JiangP2020RAA....20...64J} between July 2025 and February 2026, with on-source integration times of 2~h on 2025 July 20, 3~h on 2025 September 4, 2~h on 2025 September 23, 2~h on 2025 October 11, and 1~h on 2026 February 20, in total about 10~h on source (see Table~\ref{tab:pulsepara}). The telescope is pointed at the source position reported by CHIME \cite{DongF2025ApJ...988L..29D}: R.A.~$=16^{\rm h}34^{\rm m}29.96^{\rm s}$, Decl.~$=+44^\circ50'13.5''$ (J2000), which is consistent with those obtained by the LOFAR and VLA localisations \cite{BlootS2025AandA699A341B, DongF2025ApJ...988L..29D}. Observations covered the 1.0--1.5~GHz frequency range with 4096 frequency channels (122~kHz channel bandwidth), and full-Stokes raw data ($XX$, $YY$, $\text{Re}[XY]$, $\text{Im}[XY]$) from each channel were sampled with a time resolution of 49.152~$\mu$s. The noise diode signals with a period of 0.2~s were injected for 1~minute at the start of each session for polarization calibration.

\begin{table*}[b!]   
\centering
\caption{\footnotesize FAST observations and parameters of detected pulses from  J1634 .}
\label{tab:pulsepara}
\scriptsize
\renewcommand{\arraystretch}{0.9}
\begin{tabular}{rcrrrrrrr}
\hline
No. & TOA                &  Fluence    & FWHM & RM                    & $L/I$  & $V/I$  & $|V|/I$  &  $P/I$\\
    & (MJD)              &  (Jy~ms)   & (ms)  & ($\rm rad~m^{-2}$)     & (\%) & (\%) & (\%) & (\%)\\
\hline
  \multicolumn{9}{c}{\bf 2025-07-20 (2~h):} \\ \hline
  1  & 60876.4740637170  & 213$\pm$43  & 994  &   -2.7$\pm$4.8  &  4$\pm$3 & -94$\pm$3 & 94$\pm$3   & 94$\pm$3  \\
  2  & 60876.5033093754  & 134$\pm$27  & 1548 &    9.4$\pm$2.6  &  4$\pm$3 & -86$\pm$3 & 86$\pm$3   & 86$\pm$3  \\
  3  & 60876.5227895873  & 251$\pm$50  & 3800 &                 &          & -93$\pm$3 & 93$\pm$3   & 93$\pm$3  \\
  4  & 60876.5326138706  &  44$\pm$9   & 919  &    6.9$\pm$2.1  & 60$\pm$3 & -15$\pm$3 & 17$\pm$3   & 62$\pm$3  \\ \hline
  \multicolumn{9}{c}{\bf 2025-09-04 (3~h):} \\ \hline
  1  & 60922.3842178982  & 280$\pm$56  & 780  &  7.4$\pm$0.7  & 13$\pm$3 & -97$\pm$3 & 97$\pm$3   & 98$\pm$3  \\
  2  & 60922.4134488475  &  55$\pm$11  & 1736 & -3.0$\pm$2.5  & 12$\pm$3 & -83$\pm$3 & 83$\pm$3   & 84$\pm$4  \\
  3  & 60922.4328986216  & 569$\pm$114 & 1346 &  0.5$\pm$1.8  & 13$\pm$3 & -98$\pm$3 & 98$\pm$3   & 99$\pm$3  \\
  4  & 60922.4523412595  &0.11$\pm$0.03& 2743 &  3.2$\pm$0.9  & 32$\pm$4 & -20$\pm$5 & 21$\pm$5   & 38$\pm$7  \\
  5  & 60922.4621304447  &  70$\pm$14  & 2579 &  0.3$\pm$2.8  &  1$\pm$3 & -90$\pm$3 & 90$\pm$3   & 90$\pm$3  \\
  6  & 60922.4815876462  & 306$\pm$61  & 2240 &  3.4$\pm$2.1  &  6$\pm$3 & -97$\pm$3 & 97$\pm$3   & 97$\pm$3  \\ \hline
 \multicolumn{9}{c}{\bf 2025-09-23 (2~h):} \\ \hline
  1  & 60941.3226638680  & 770$\pm$154 & 3410 &  6.1$\pm$2.1  &  9$\pm$3 & -96$\pm$3 & 96$\pm$3   & 97$\pm$3  \\
  2  & 60941.3420364553  &  43$\pm$8   & 1258 &  0.8$\pm$1.8  & 20$\pm$3 & -45$\pm$3 & 47$\pm$3   & 49$\pm$3  \\
  3  & 60941.3518789430  &  74$\pm$15  & 881  &  1.6$\pm$1.6  & 17$\pm$3 & -79$\pm$3 & 79$\pm$3   & 81$\pm$3  \\
  4  & 60941.3713544946  & 542$\pm$108 & 717  &  2.7$\pm$2.4  & 16$\pm$3 & -97$\pm$3 & 97$\pm$3   & 99$\pm$3  \\
  5  & 60941.3907152853  &  26$\pm$5   & 6908 &  2.6$\pm$2.8  & 36$\pm$4 & -46$\pm$4 & 47$\pm$3   & 59$\pm$3  \\ \hline
 \multicolumn{9}{c}{\bf 2025-10-11 (2~h):} \\ \hline
  1  & 60959.2872766738  & 577$\pm$115 & 1233 &  7.6$\pm$1.9  & 10$\pm$3 & -98$\pm$3 & 98$\pm$3   & 99$\pm$3  \\
  2  & 60959.3359658441  & 277$\pm$56  & 1422 & 12.4$\pm$2.2  &  7$\pm$3 & -99$\pm$3 & 99$\pm$3   & 99$\pm$3  \\
  3  & 60959.3553167316  &  57$\pm$11  & 9412 &  4.7$\pm$3.5  & 27$\pm$3 & -64$\pm$3 & 65$\pm$3   & 70$\pm$3  \\ \hline
 \multicolumn{9}{c}{\bf 2026-02-20 (1~h):} \\ \hline
  1  & 61091.9465090529  & 85$\pm$17   & 679  &  8.8$\pm$2.2  & 84$\pm$3 &  17$\pm$3 & 18$\pm$3   & 85$\pm$3  \\
  2  & 61091.9658573190  & 564$\pm$113 & 6933 &  3.3$\pm$5.5  & 17$\pm$3 & -97$\pm$3 & 97$\pm$3   & 99$\pm$3  \\
\hline
\end{tabular}
 \end{table*}

\begin{figure}[t!]
\centering
\includegraphics[width=0.245\textwidth]{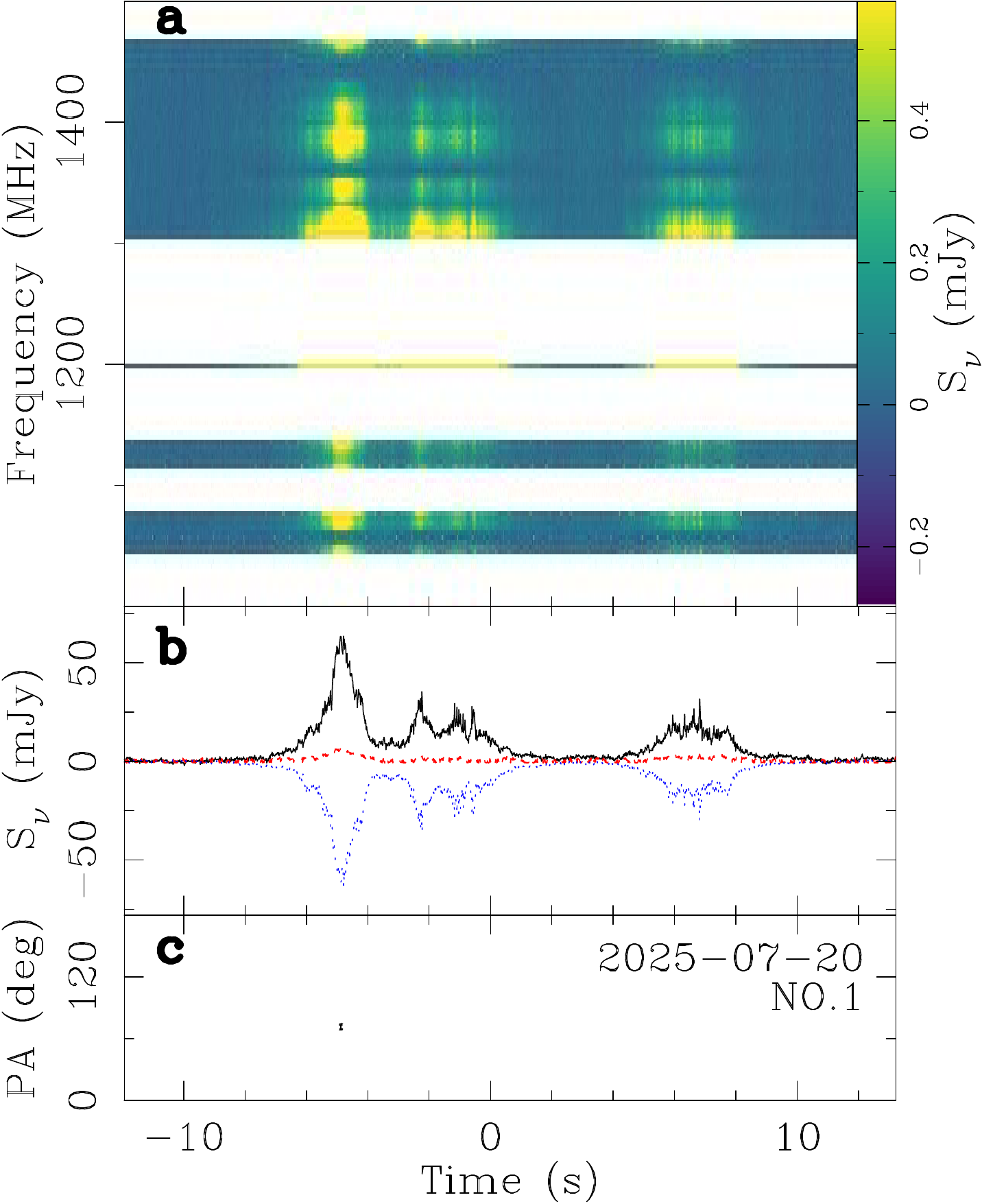}
\includegraphics[width=0.245\textwidth]{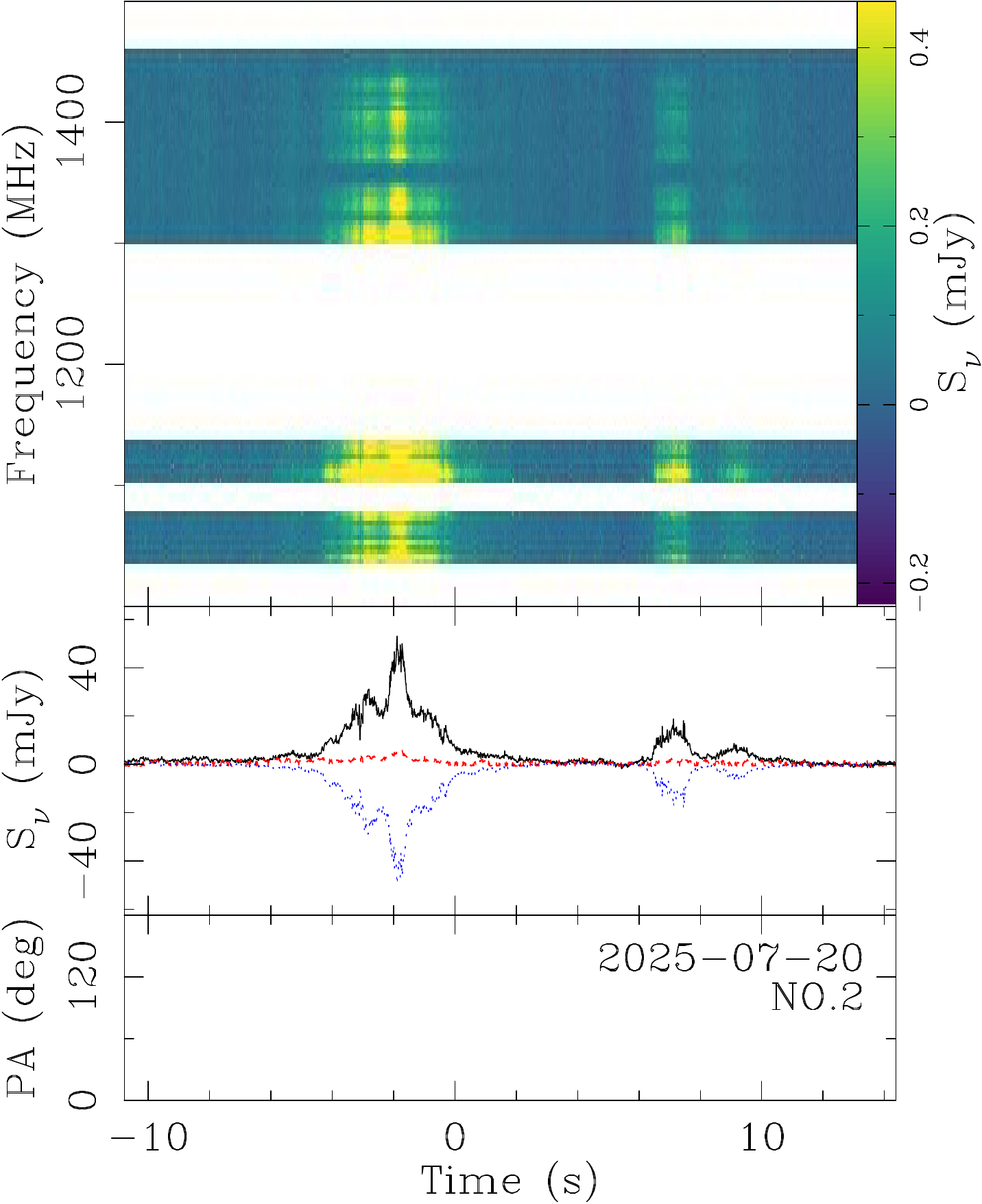}
\includegraphics[width=0.245\textwidth]{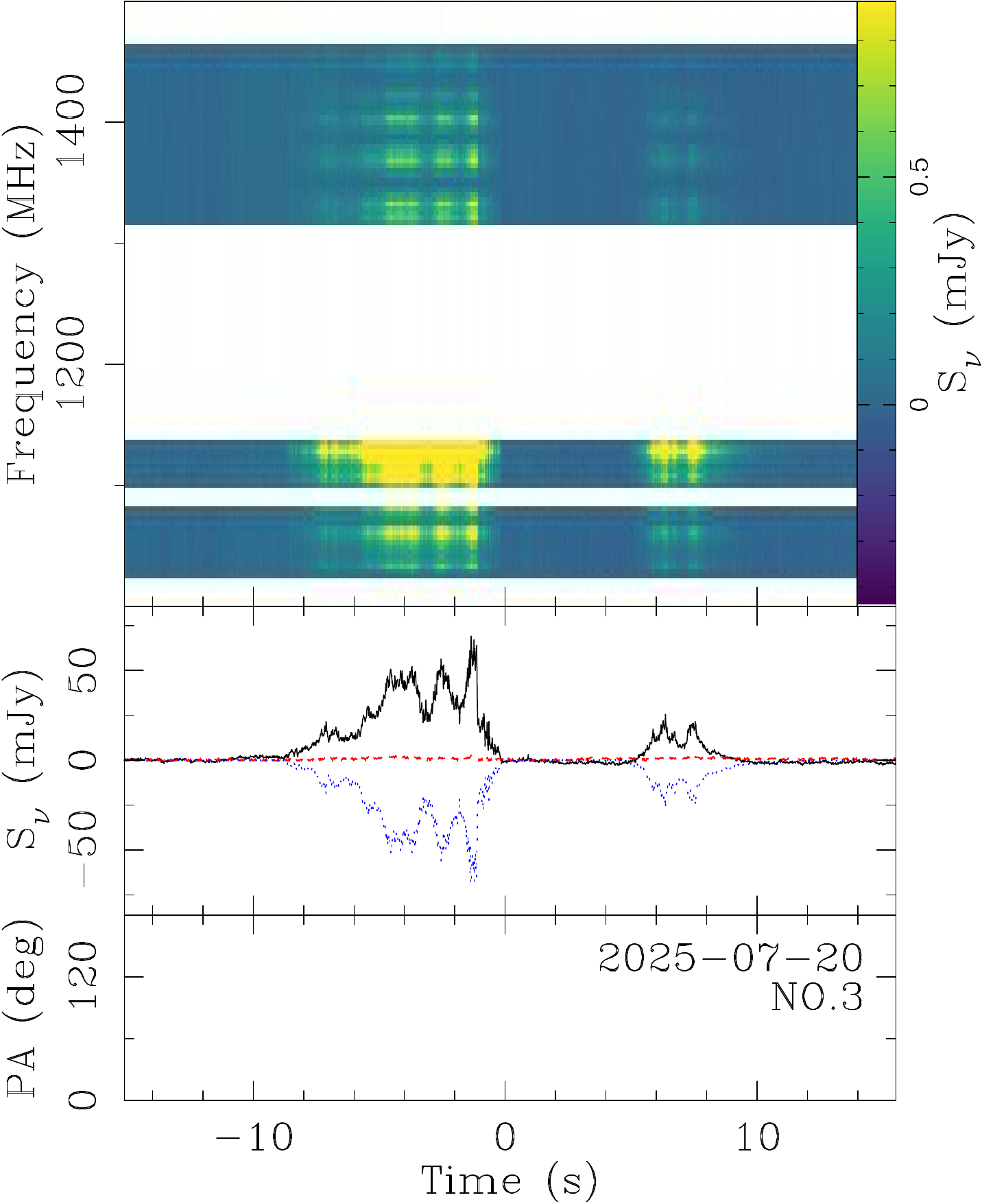}
\includegraphics[width=0.245\textwidth]{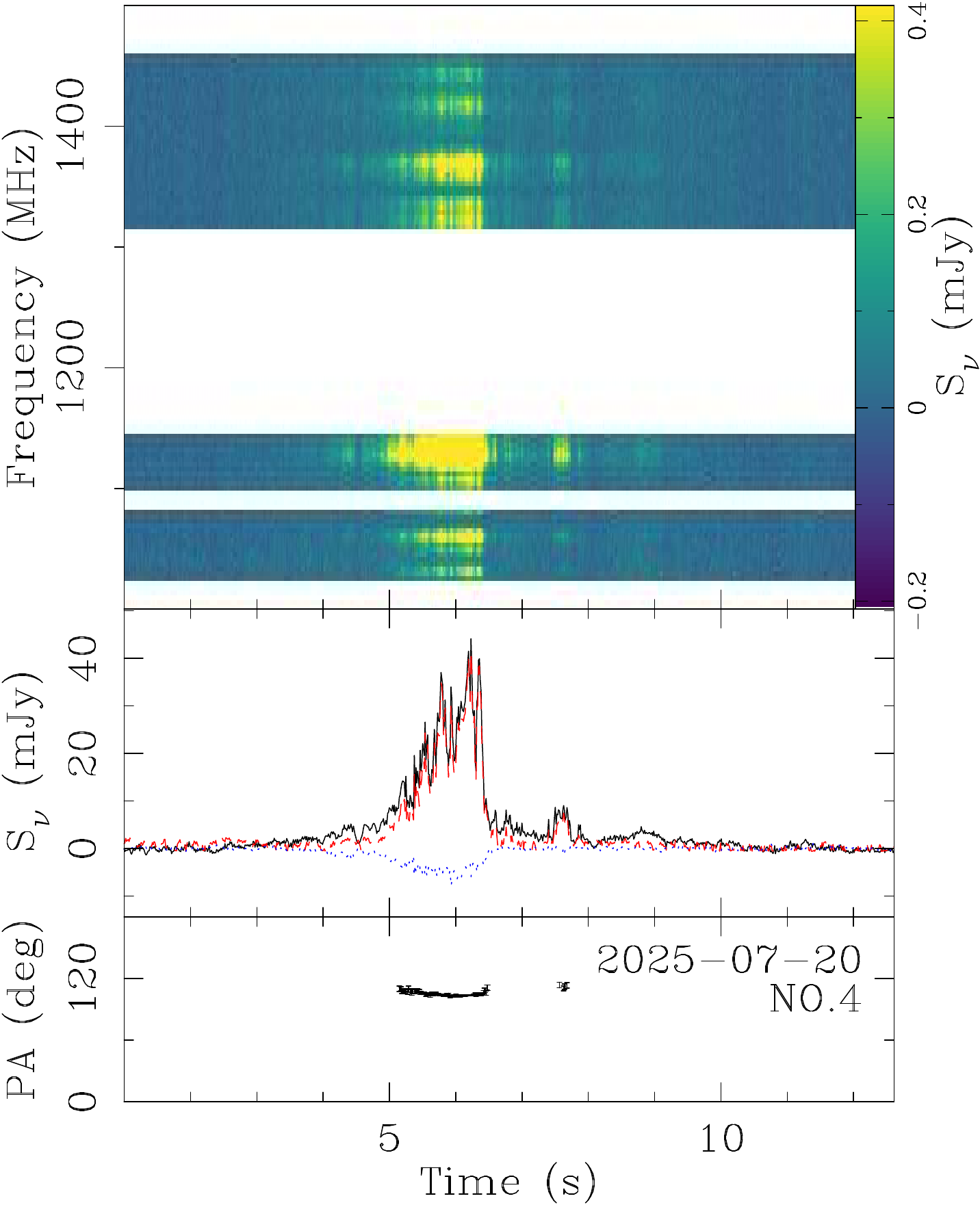}\\[2mm]
\includegraphics[width=0.245\textwidth]{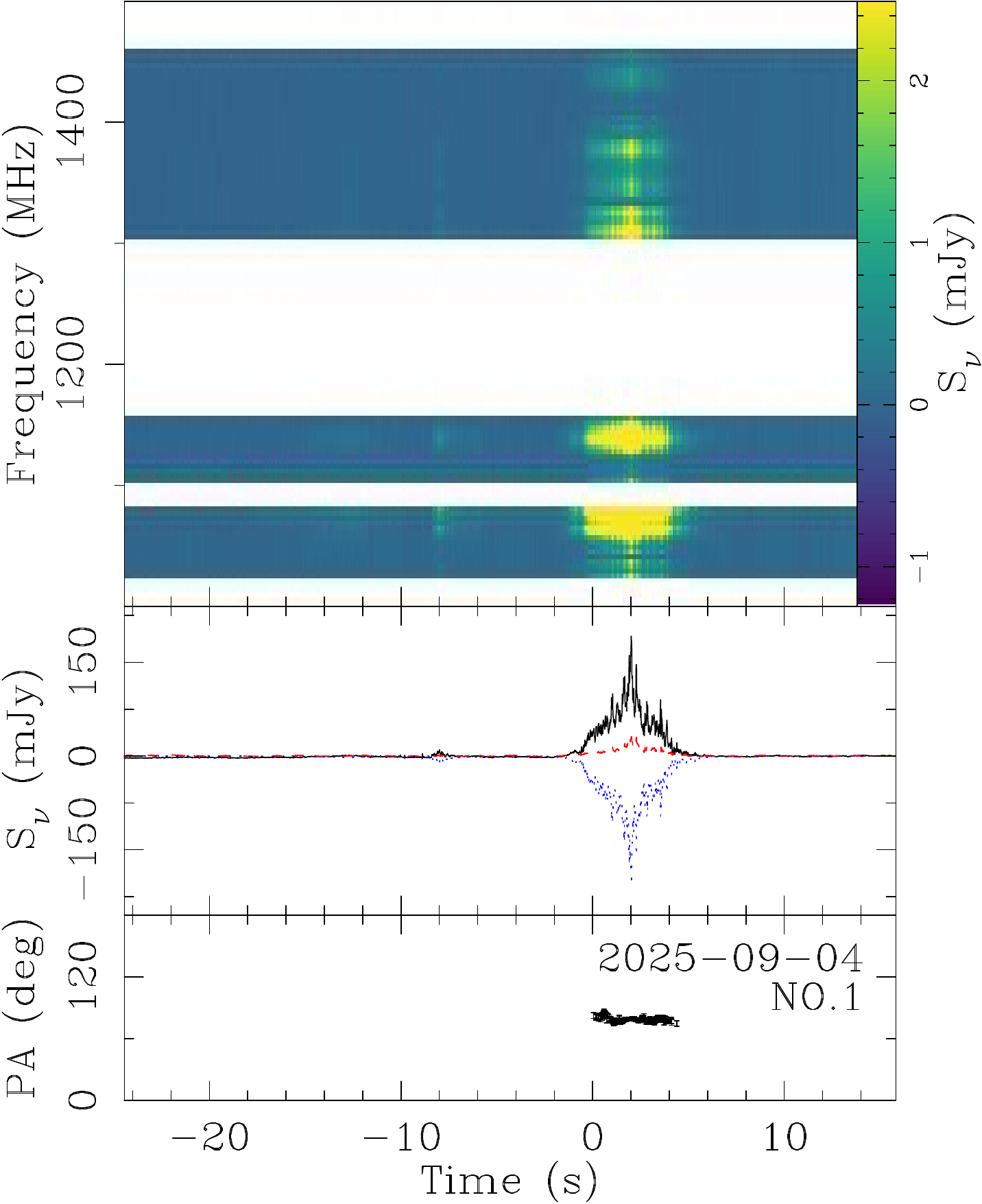}
\includegraphics[width=0.245\textwidth]{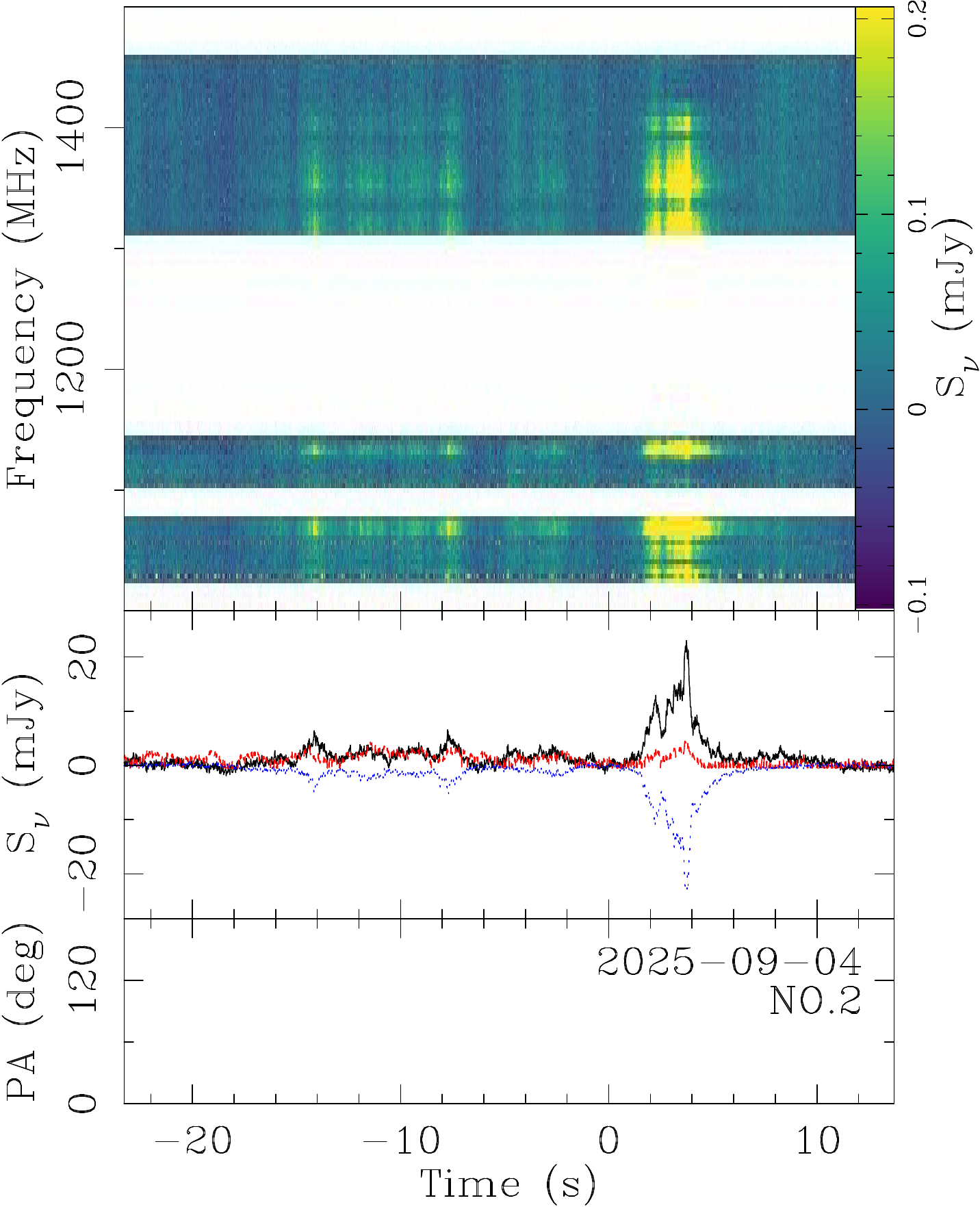}
\includegraphics[width=0.245\textwidth]{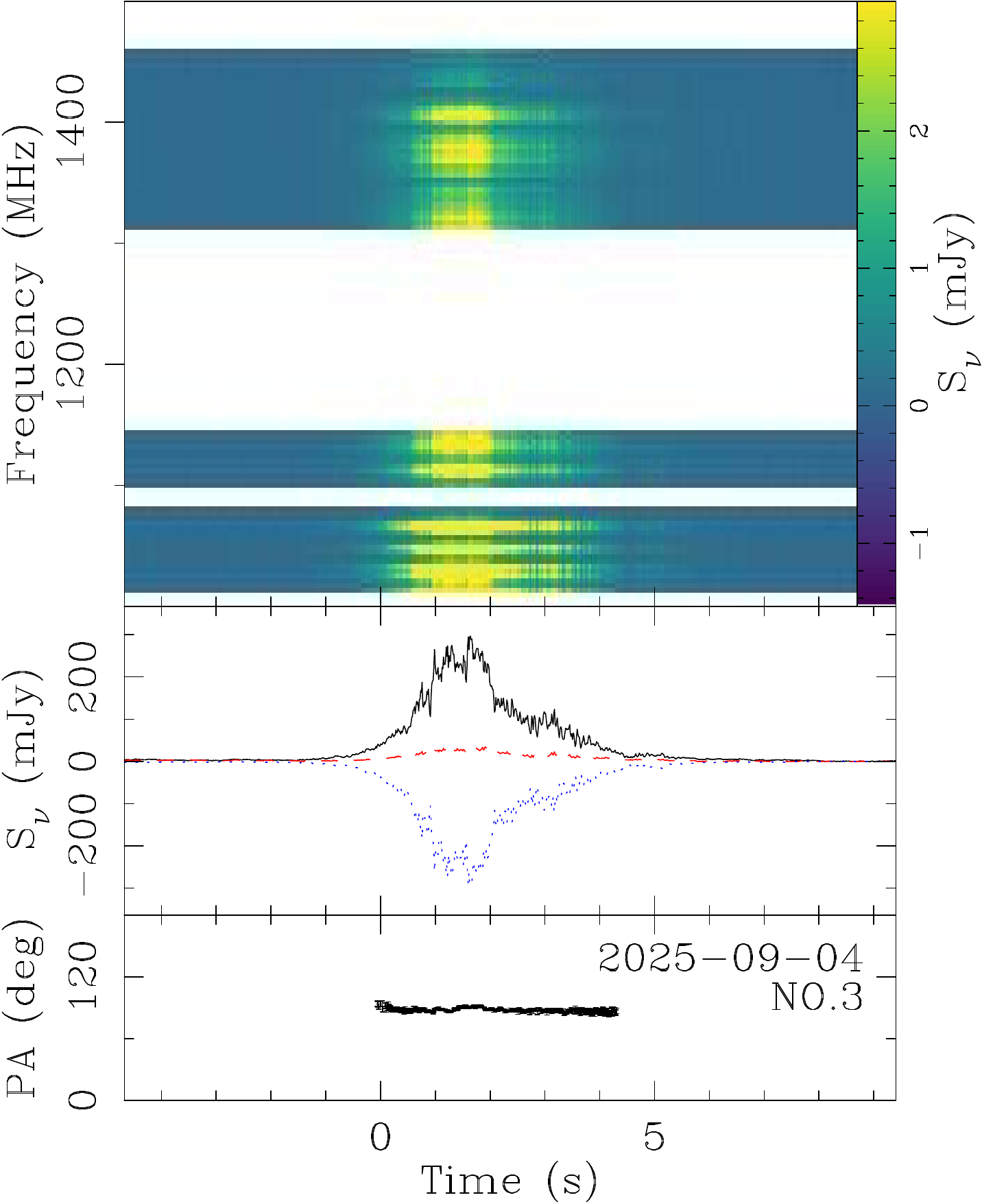}
\includegraphics[width=0.245\textwidth]{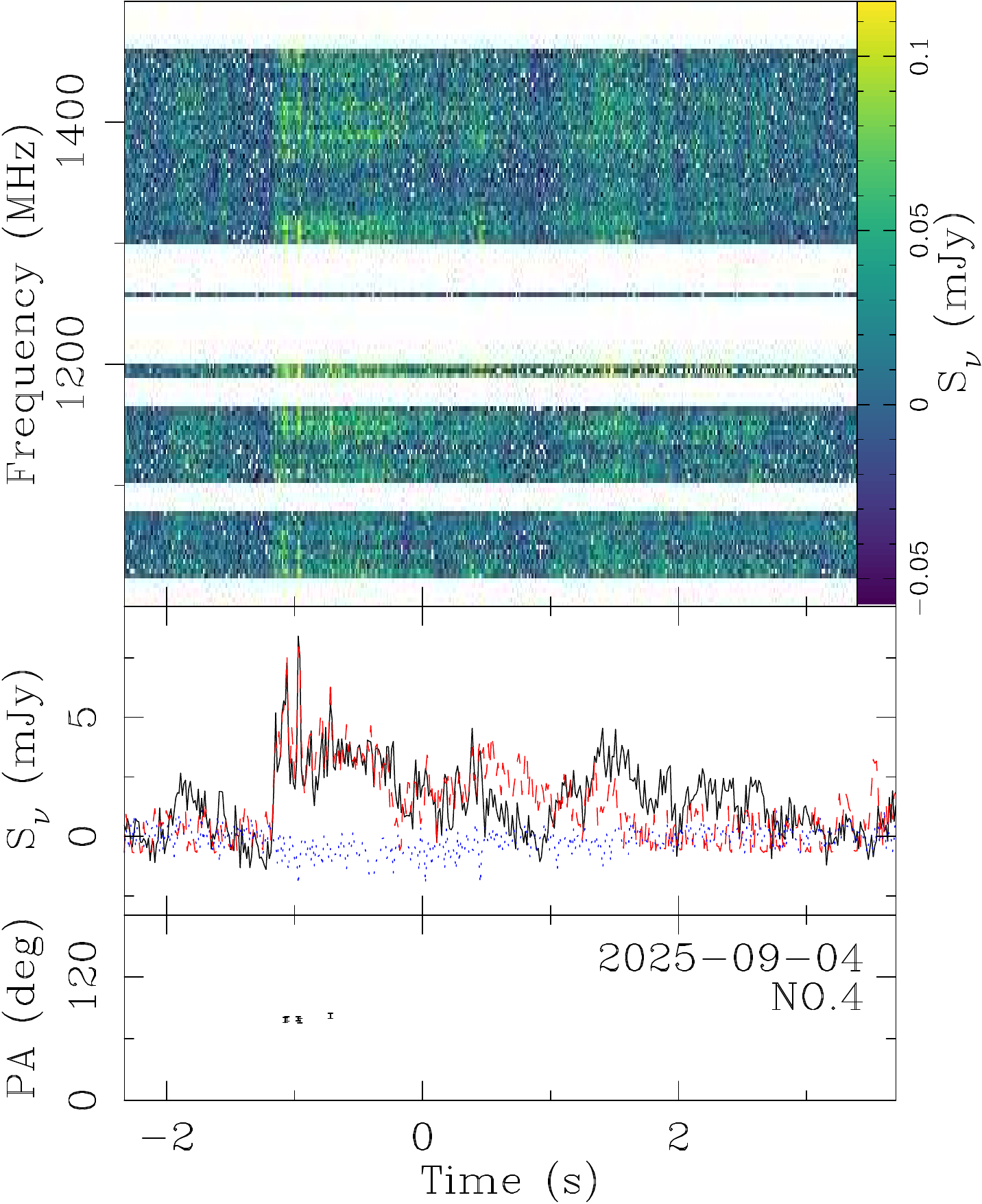}\\[2mm]
\includegraphics[width=0.245\textwidth]{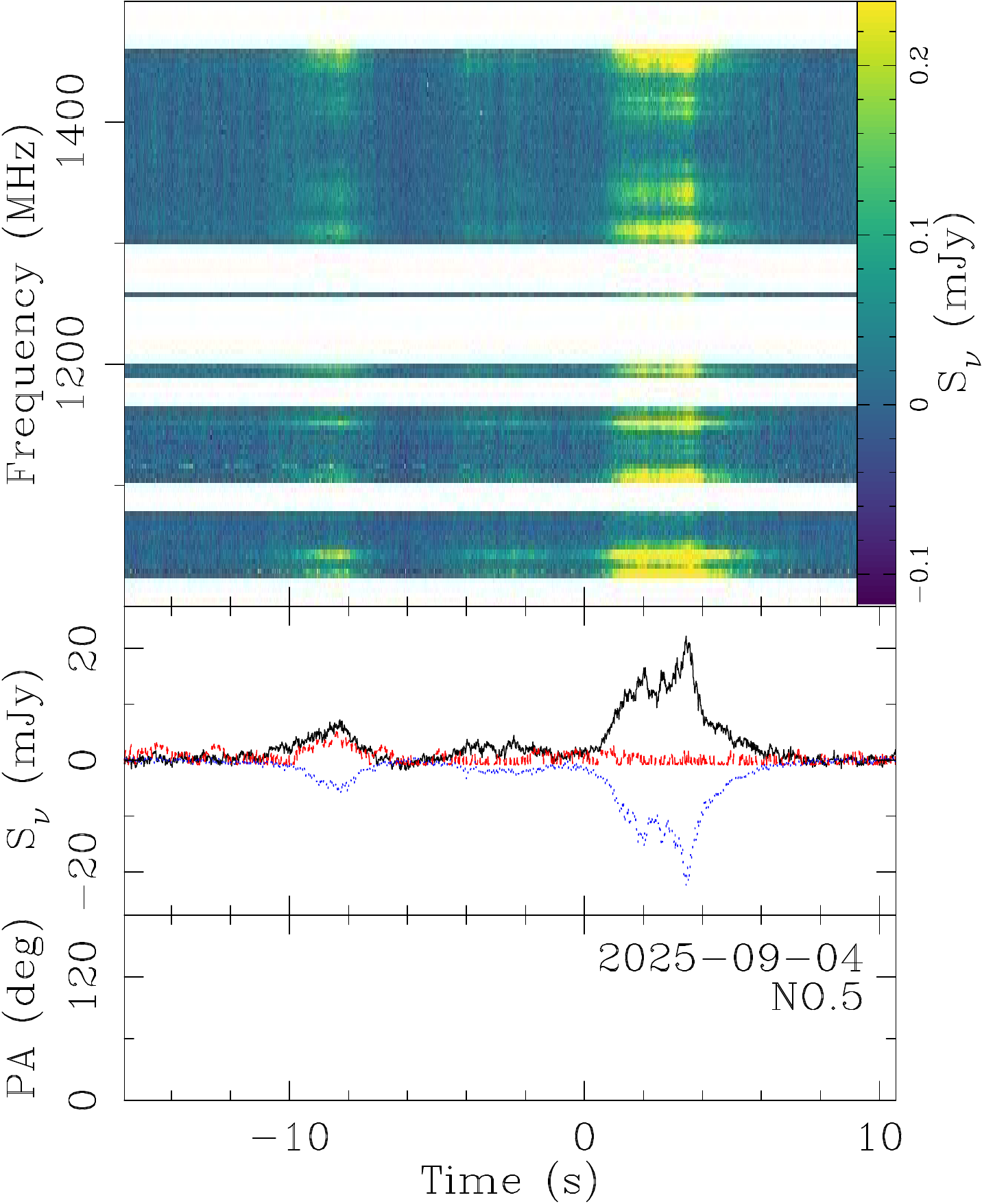}
\includegraphics[width=0.245\textwidth]{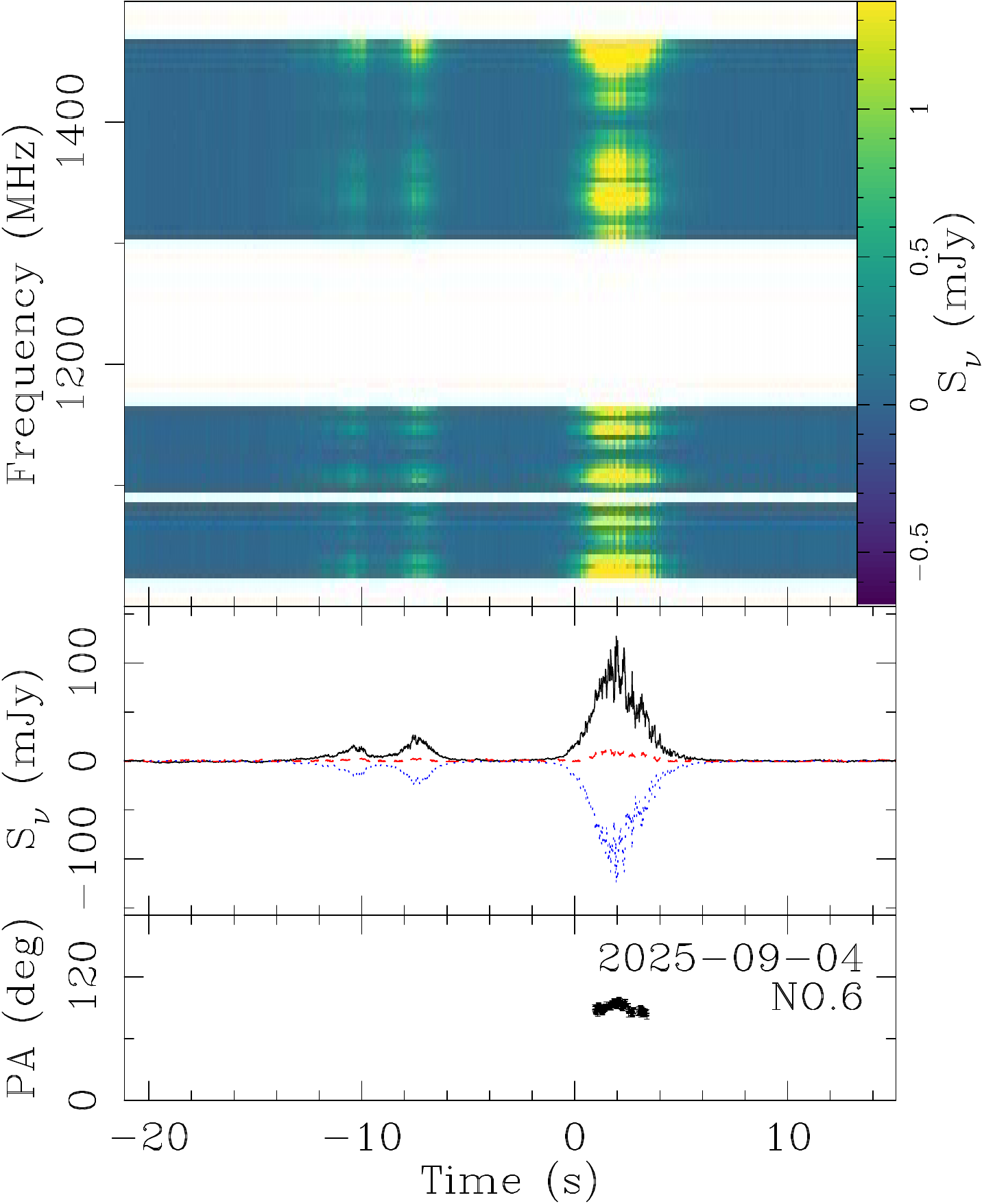}
\includegraphics[width=0.245\textwidth]{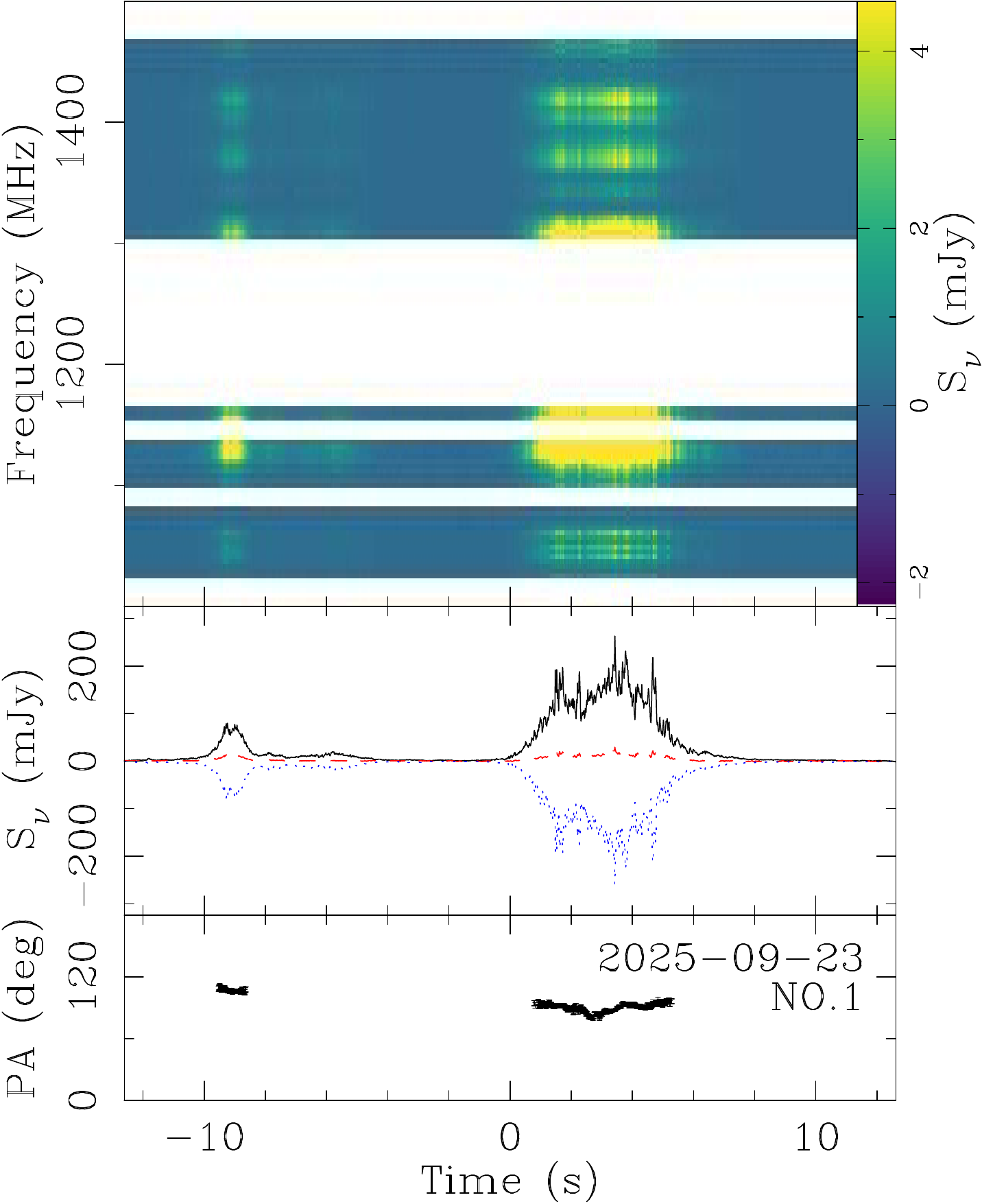}
\includegraphics[width=0.245\textwidth]{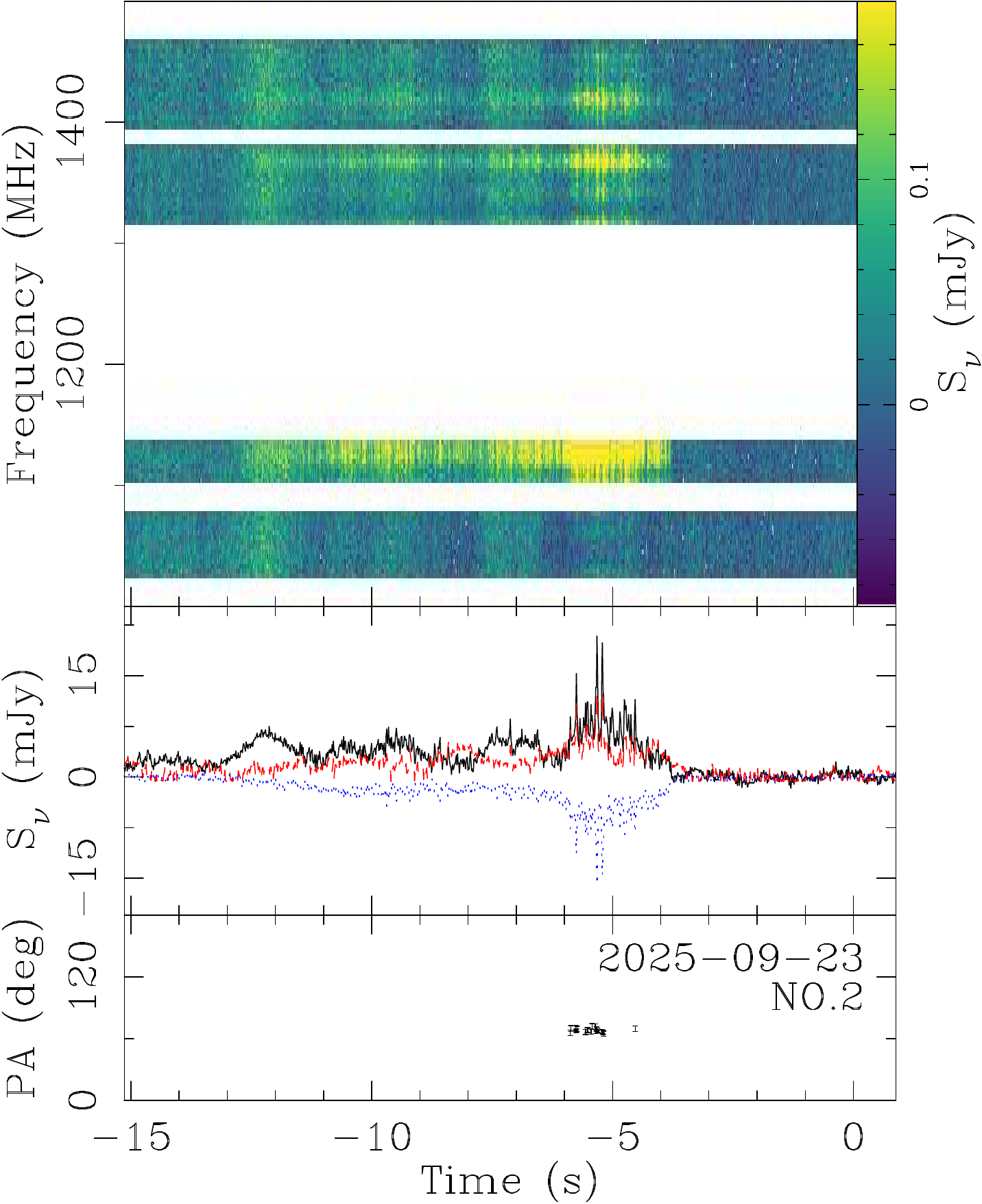}\\[2mm]
\caption{\footnotesize {\bf Polarization profiles and dynamic spectra of 20 detected pulses by FAST.}
\textbf{a}, Dynamic spectrum of total intensity. We removed channels with radio-frequency interference.
\textbf{b}, Polarization profiles: total intensity ($I$) is plotted as a solid line, linearly polarized intensity ($L$) as a dashed line, and circularly polarized intensity ($V$) as a dotted line. 
\textbf{c}, Position angles (PA) of linear polarized intensity for the bins with $L>10\sigma_L$, where $\sigma_L$ was obtained from off-pulse phases. FAST observation date and pulse number are marked in this subpanel. For all pulses plotted here, the time resolution is $\sim$12.58~ms, downsampled by a factor of 256 from the original data with a sampling time of 49.152~$\mu$s.  -- to be continued. 
}
\label{fig:eachpulse}
\end{figure}
\addtocounter{figure}{-1}
\begin{figure}[t!]
\centering
\includegraphics[width=0.245\textwidth]{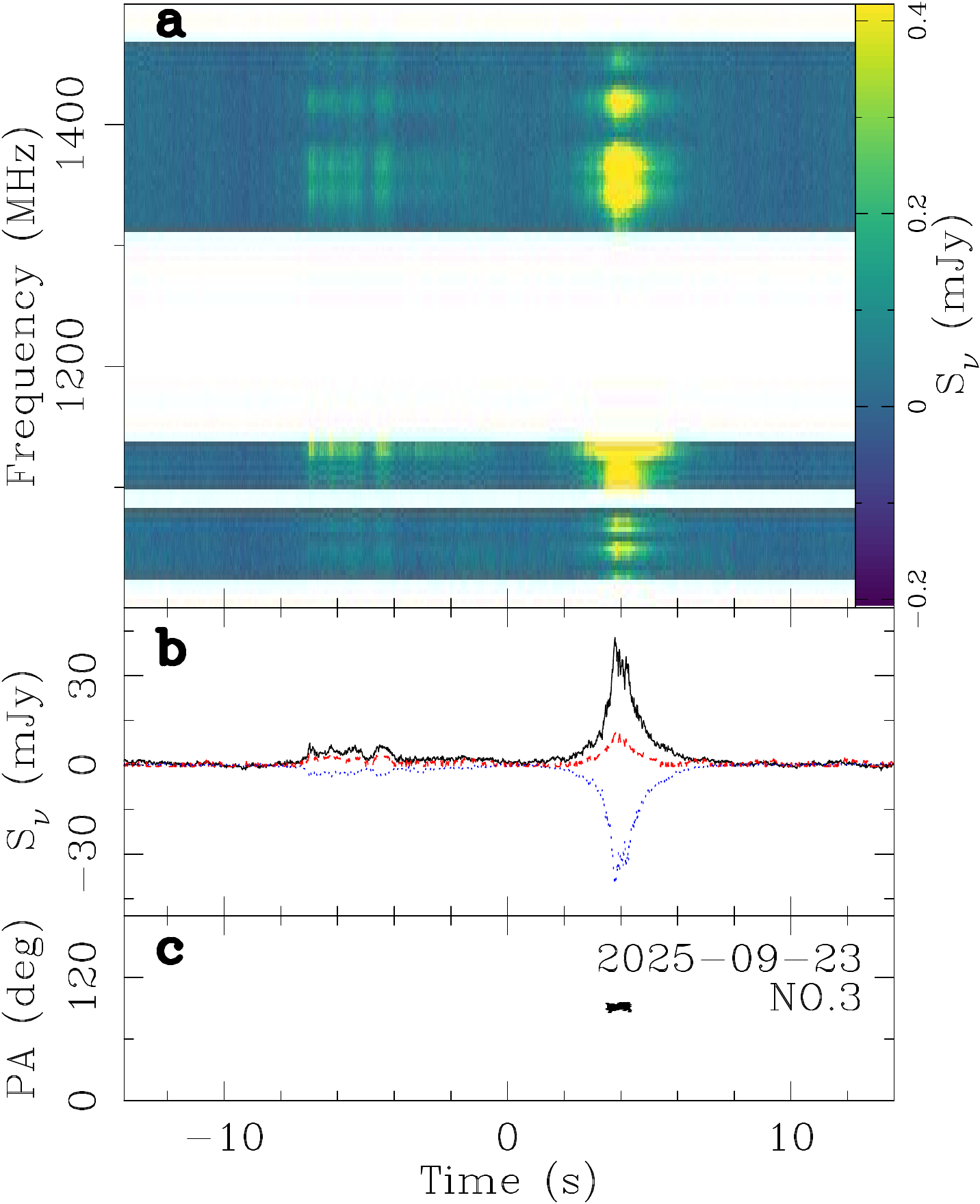}
\includegraphics[width=0.245\textwidth]{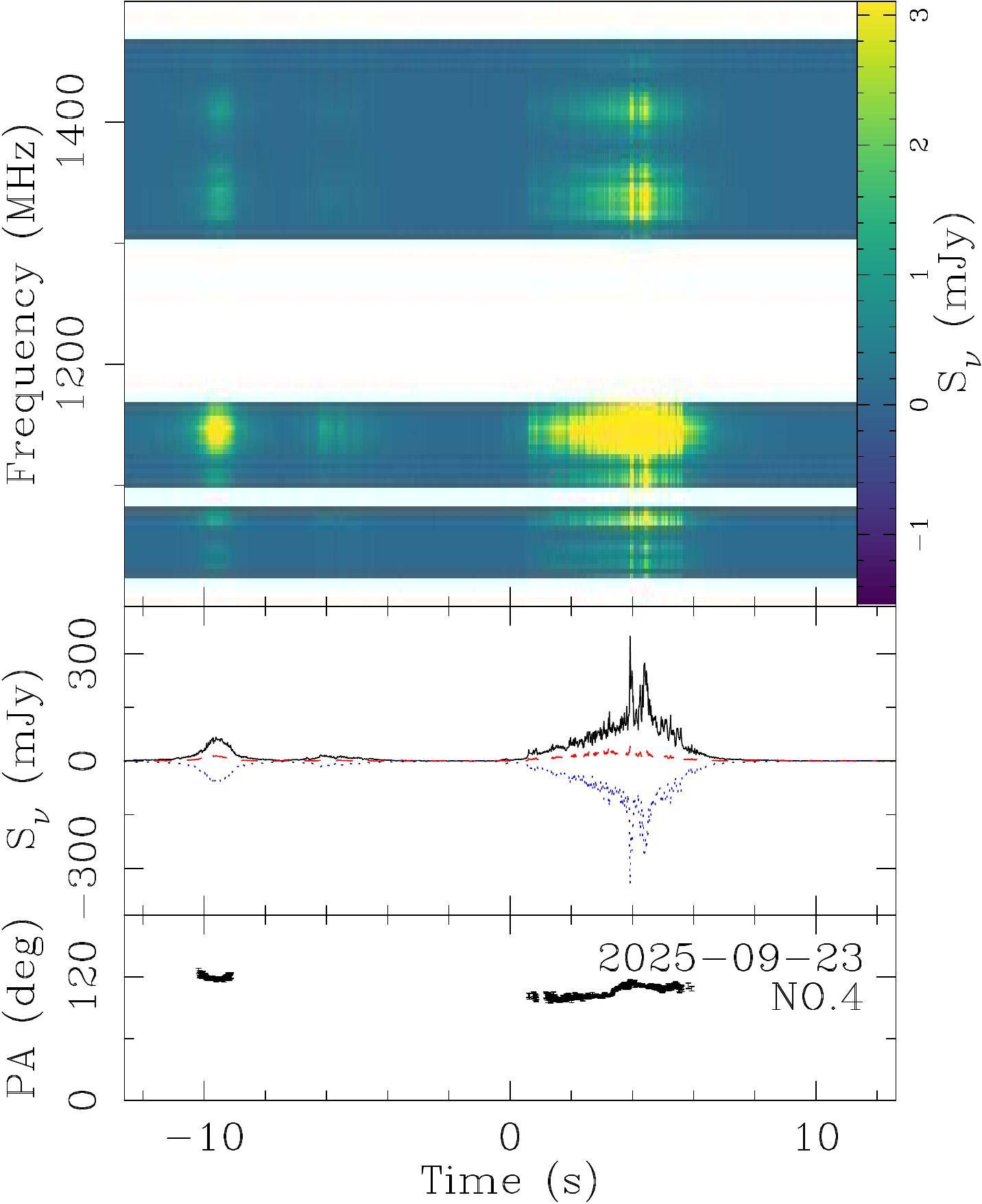}
\includegraphics[width=0.245\textwidth]{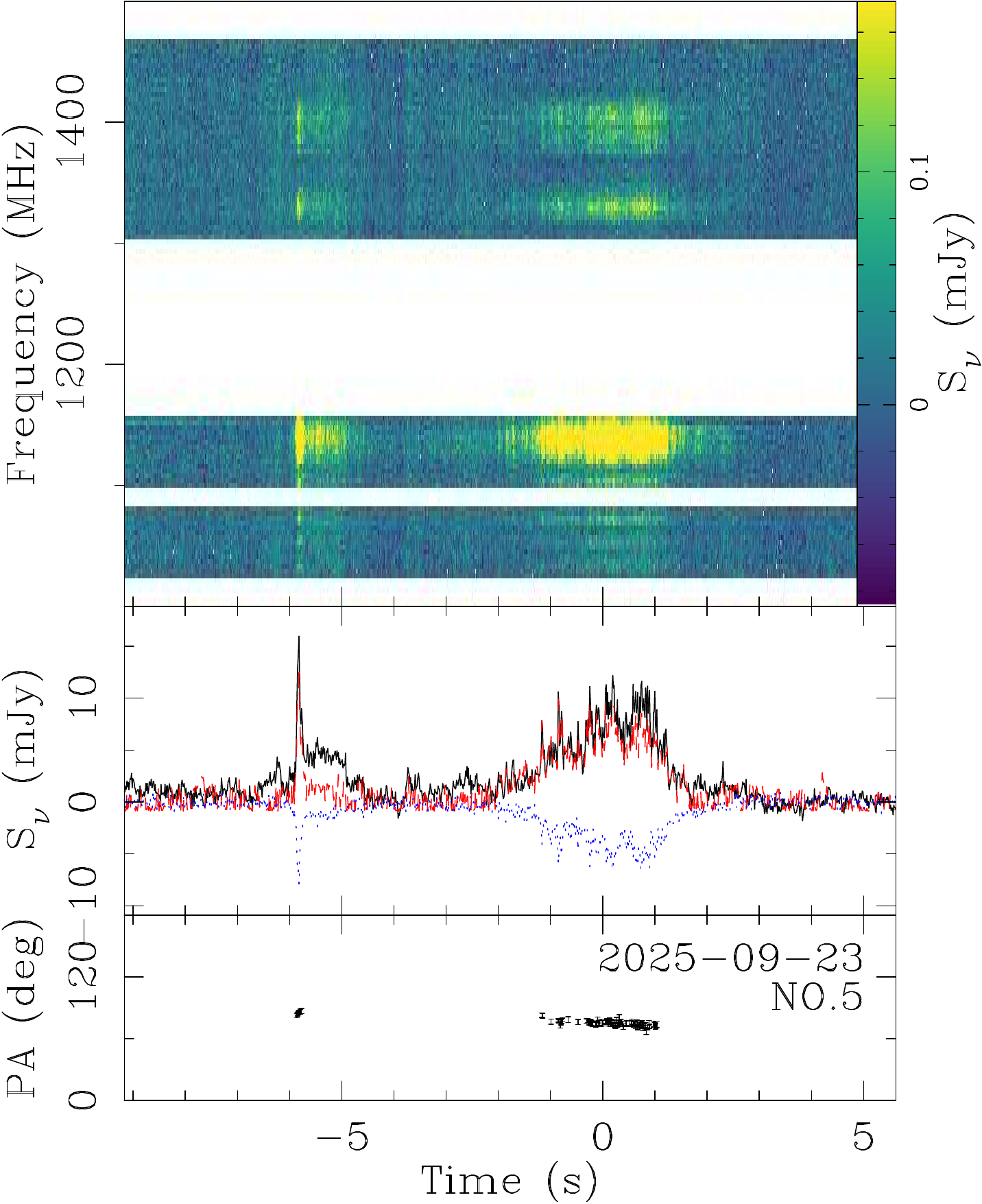}
\includegraphics[width=0.245\textwidth]{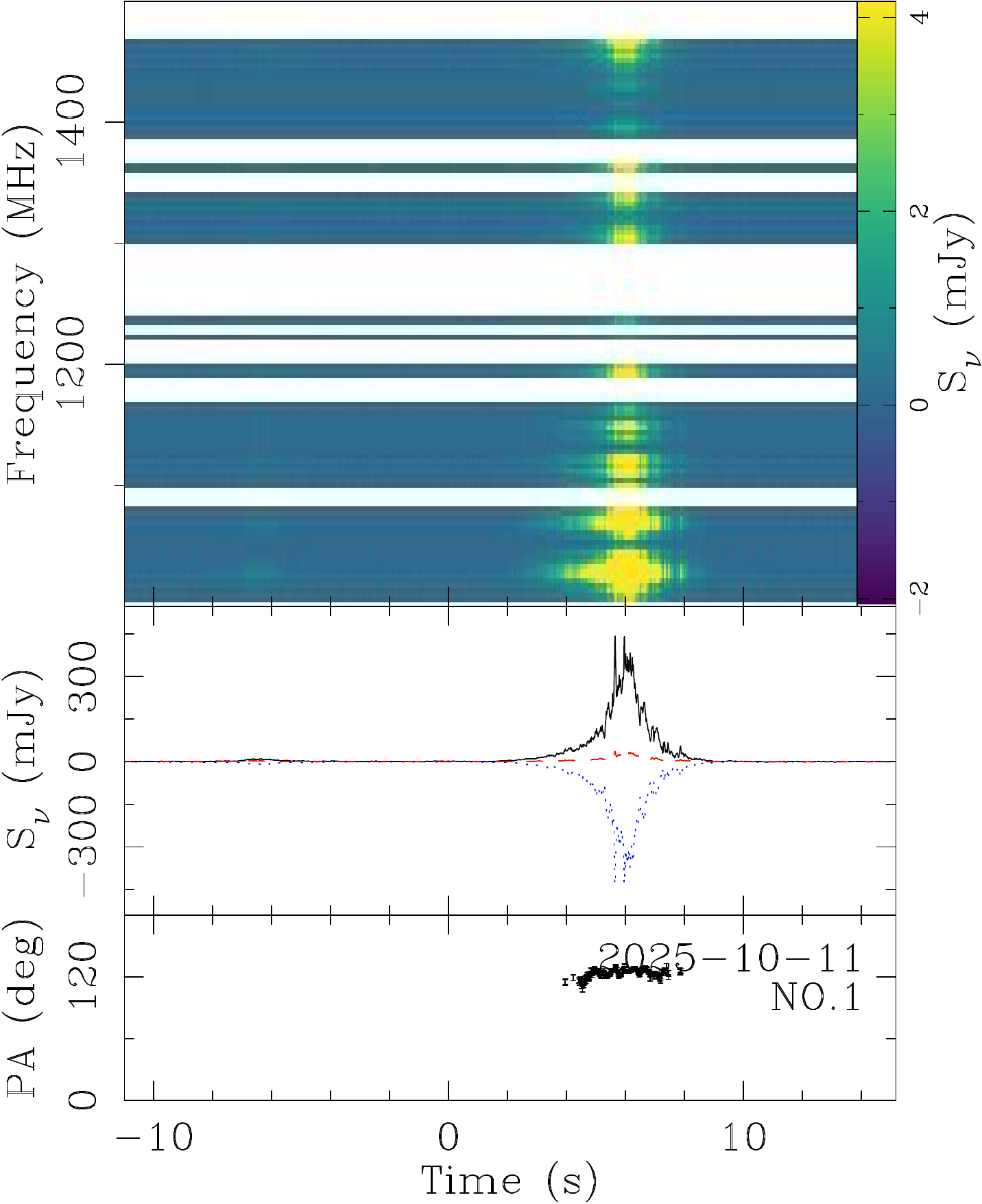} \\[2mm]
\includegraphics[width=0.245\textwidth]{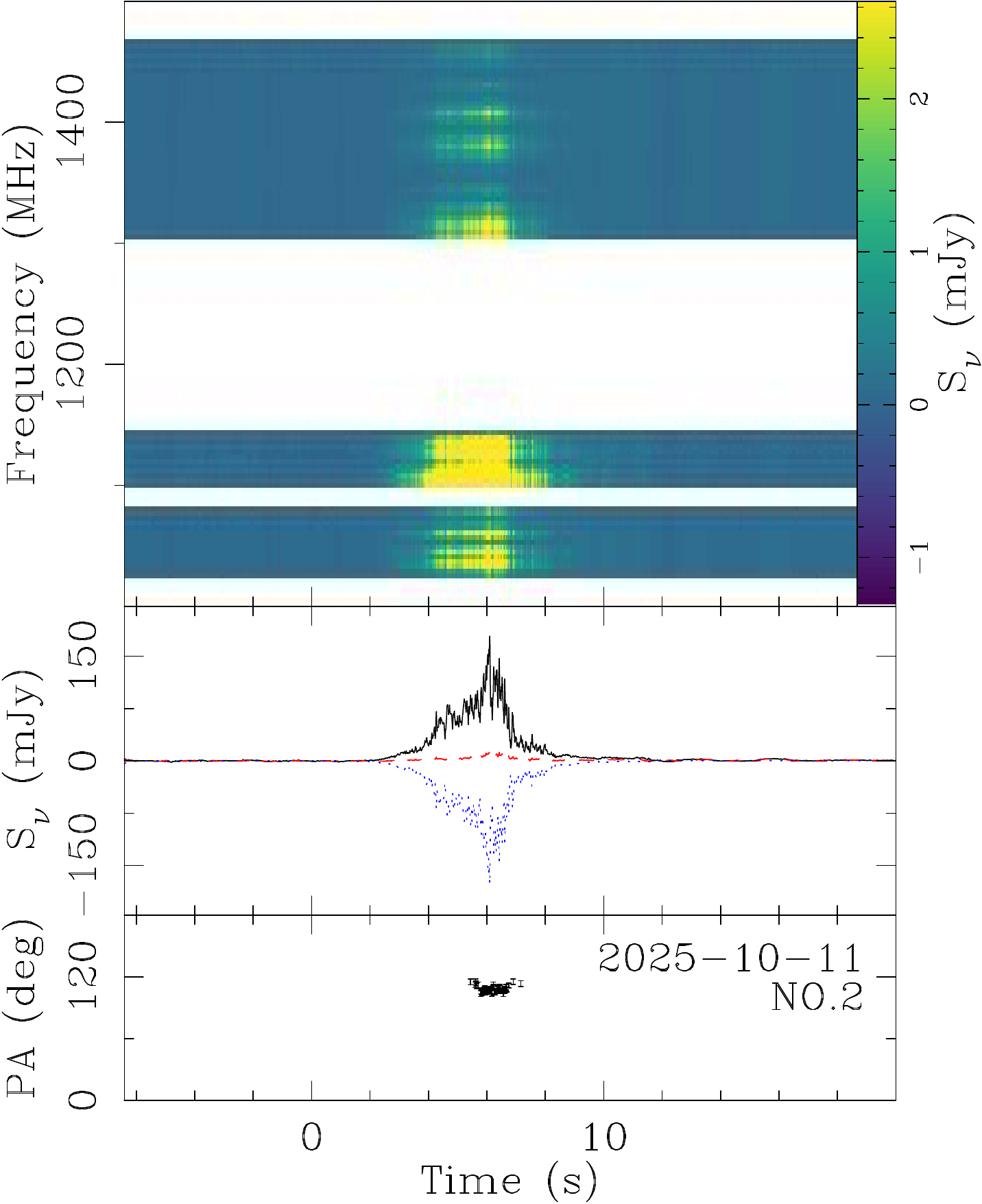}
\includegraphics[width=0.245\textwidth]{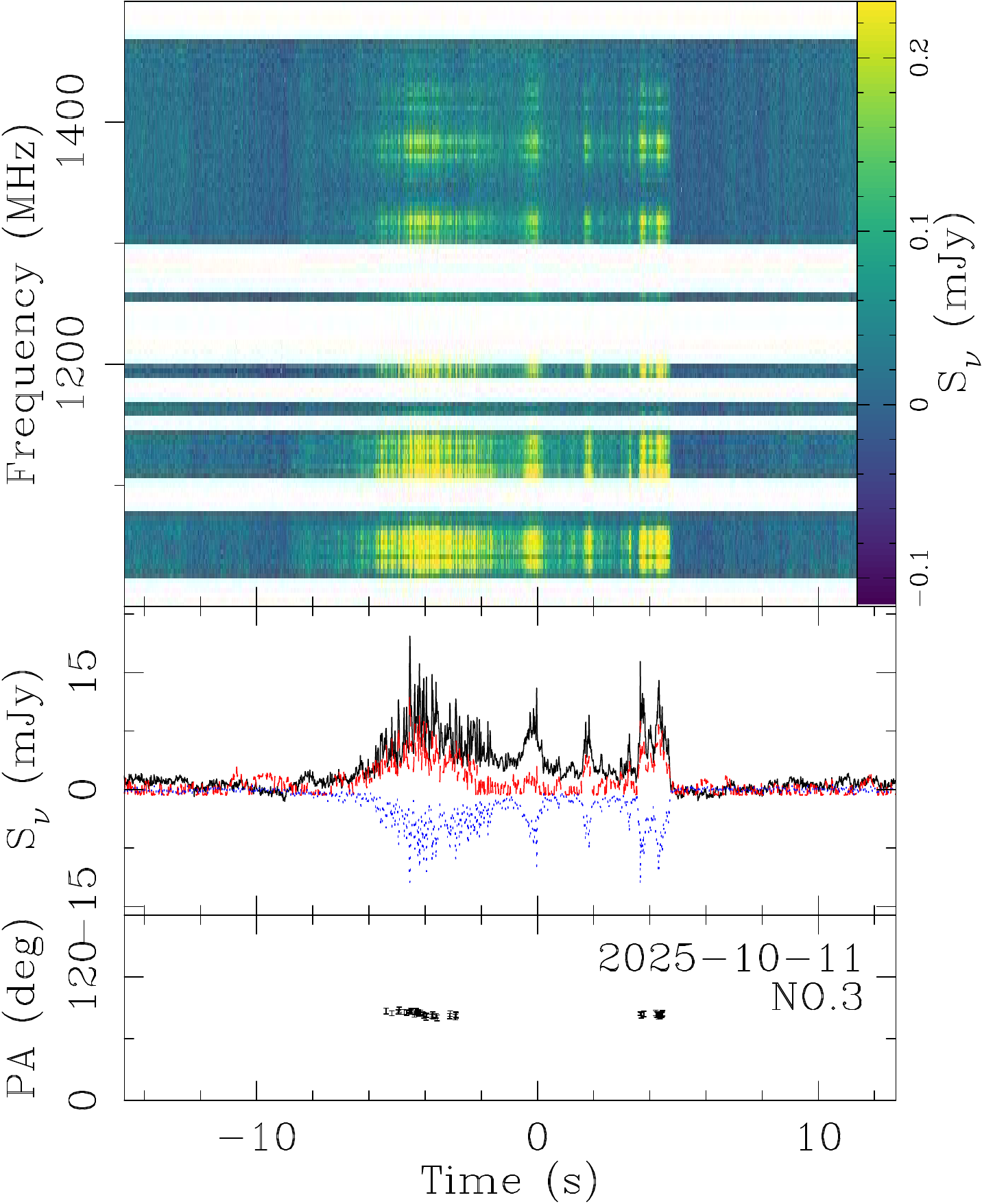}
\includegraphics[width=0.245\textwidth]{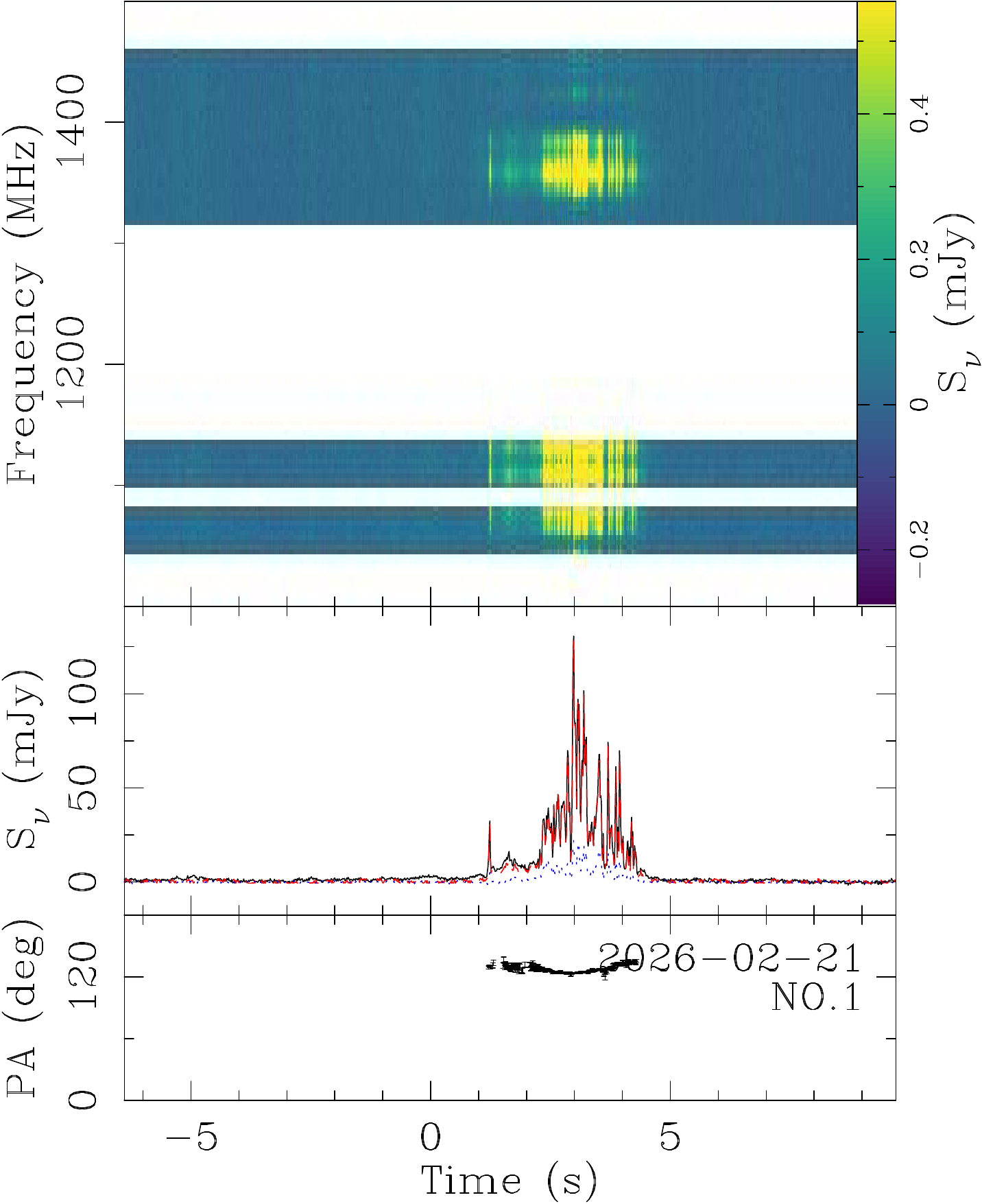}
\includegraphics[width=0.245\textwidth]{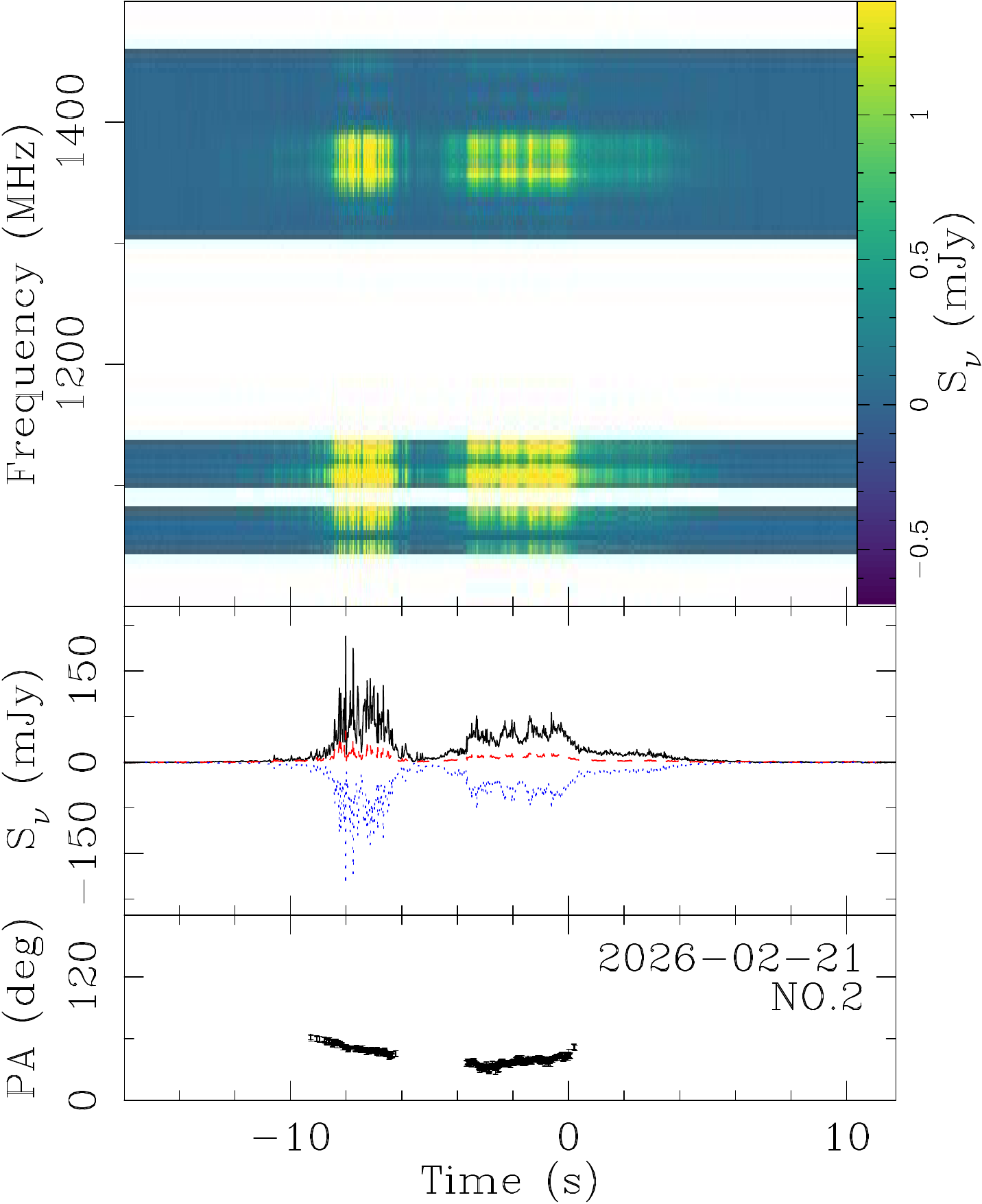}
\caption{\footnotesize {\bf Polarization properties and dynamic spectrum for each pulse.} -- continued.
}
\end{figure}

Before searching for pulsed emission, we combined the raw data from the $XX$ and $YY$ polarization channels to form the total-intensity series for each frequency channel \cite{Han2021RAA....21..107H}, weighting them by the root-mean-square (rms) values of the polarization channels. For pulse detection, the data were downsampled by a factor of four  ($\delta t$ from  49.152~$\mu$s to 196.608~$\mu$s), and then dedispersed over a dispersion measure (DM) range of 3 to 1000~pc~cm$^{-3}$ with a step of 1~pc~cm$^{-3}$ using standard incoherent dedispersion \cite{LorimerKramer2012}. We generated the time--DM diagrams and manually inspected them for dispersed pulse signals, following the procedures in Ref.\cite{Zhou2023RAA....23j4001Z}. \EXTFIG{fig:eachpulse} shows the dynamic spectrum and polarization profiles for 20 detected pulses from FAST observations.

After detecting the pulses (Table~\ref{tab:pulsepara}), we went back to the total-intensity data series at 49.152~$\mu$s resolution to determine the best DM value by maximizing the temporal profile sharpness of the brightest pulse, following the procedures described in Ref.\cite{Hessels2019ApJ...876L..23H}. 
We obtained $\rm{DM}=25.11\pm0.21~\rm{pc~cm^{-3}}$, which is consistent with the measurements by the CHIME ($25.0\pm0.2~\rm{pc~cm^{-3}}$) \cite{DongF2025ApJ...988L..29D} and LOFAR ($22.5\pm5.5~\rm{pc~cm^{-3}}$) \cite{BlootS2025AandA699A341B}. Using the Galactic electron density models YMW16 \cite{YMW16} and NE2025 \cite{NE2025}, we estimated the source distance to be 2.0 or 3.0~kpc, respectively, and therefore adopt a fiducial value of $D = 2.5~\rm{kpc}$ for follow-up calculations.

\begin{figure}[tb]
\centering
\includegraphics[width=0.5\textwidth]{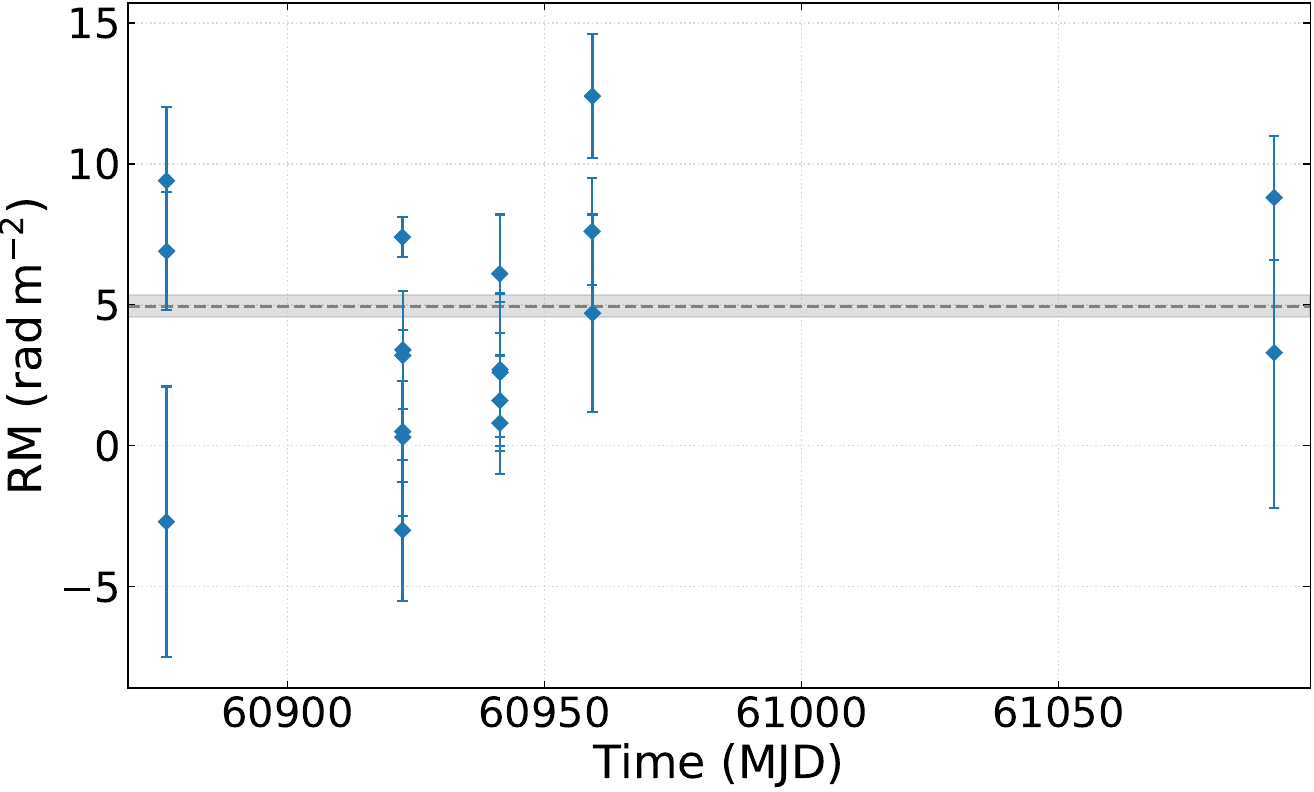}
\caption{\footnotesize
    \textbf{Rotation measures of J1634 from FAST observation sessions.}
    After correcting the ionospheric RM contributions, we obtained slightly different but consistent RMs at different observational dates (MJD). The weighted average RM is $4.9\pm0.4$~rad~m$^{-2}$ (dashed line and 1$\sigma$ shaded band).
}
\label{fig:RM-MJD}
\end{figure}

We extracted a short on-pulse segment of each pulse and used \textsc{DSPSR} \cite{vanStraten2011PASA...28....1V} to fold the switched noise-diode signal; the resulting calibration solution was applied to the pulse data, transforming the four polarization channels ($XX$, $YY$, $X^*Y$ and $XY^*$) into full Stokes parameters ($I$, $Q$, $U$ and $V$).
Flux densities were calibrated against the off-pulse noise, $\sigma = T_{\rm sys}/(G_0\sqrt{n_p~t_{\rm bin}~BW})$, where $T_{\rm sys}=22$~K is the system temperature, $G_0=16.1$~K~Jy$^{-1}$ the telescope gain \cite{JiangP2020RAA....20...64J}, $n_p=2$ the number of summed polarizations, $t_{\rm bin}$ the sampling interval and $BW$ the effective bandwidth. The flux density of each time bin is $S_i=(S/N_i)~\sigma$, with total uncertainty $\Delta S_i=\sqrt{\sigma^2+(0.2~S_i)^2}$ including a 20\% systematic calibration contribution, and the pulse fluence is $F_\nu=\sum S_i~t_{\rm bin}$ summed over bins with $S/N_i>3$.
The linear polarization $L_i=\sqrt{Q_i^2+U_i^2}$ and position angle $\psi_i=\tfrac{1}{2}\arctan(U_i/Q_i)$ were corrected for noise-induced positive bias using a standard debiasing procedure \cite{WangPF2023RAA....23j4002W} based on the off-pulse rms fluctuations $\sigma_Q$ and $\sigma_U$, with an analogous correction applied to $|V_i|$. The uncertainty in $\psi_i$ is estimated with $\sigma_\psi = 28.65^\circ \sigma_I/L_i$ when $L_i \geq 10\sigma_I$. We computed the polarization percentages $L/I$, $V/I$, $|V|/I$, and the total polarization degree $P/I=\sqrt{L^2+V^2}/I$ from sums over all phase bins with $I_i\ge3\sigma_I$, and propagated their uncertainties from the per-bin statistical errors. We obtained the total uncertainties by adding these measurement uncertainties in quadrature with a systematic contribution of $3\%$. 

We searched for Faraday rotation over $\rm RM=-1000$ to $1000~\rm{rad~m^{-2}}$ in steps of $1~\rm{rad~m^{-2}}$ using \textsc{rmsynth1d} and \textsc{rmclean1d} from \textsc{RM-Tools} \cite{VanEck2026ApJS..283...28V}. After subtracting the ionospheric contribution at each pulse arrival time, computed with IonFR \cite{Sotomayor-Beltran2013AandA552A58S}, we obtained the interstellar $\rm RM$ of each pulse. The results of $\rm RM$,  $L/I$, $V/I$, $|V|/I$ and $P/I$ for individual pulses are listed in \EXTTAB{tab:pulsepara}. \EXTFIG{fig:RM-MJD} shows the resulting $\rm RM$ as a function of FAST observational MJD, 
and there is no significant variation over the observing span. The weighted average RM is $+4.9\pm0.4$~rad~m$^{-2}$. After RM correction, we obtained polarization profiles of 20 detected pulses, as shown in Figure~\ref{fig:pulsestack} and Figure~\ref{fig:eachpulse}.

\begin{figure}[tb!]
\centering
\includegraphics[width=0.6\textwidth]{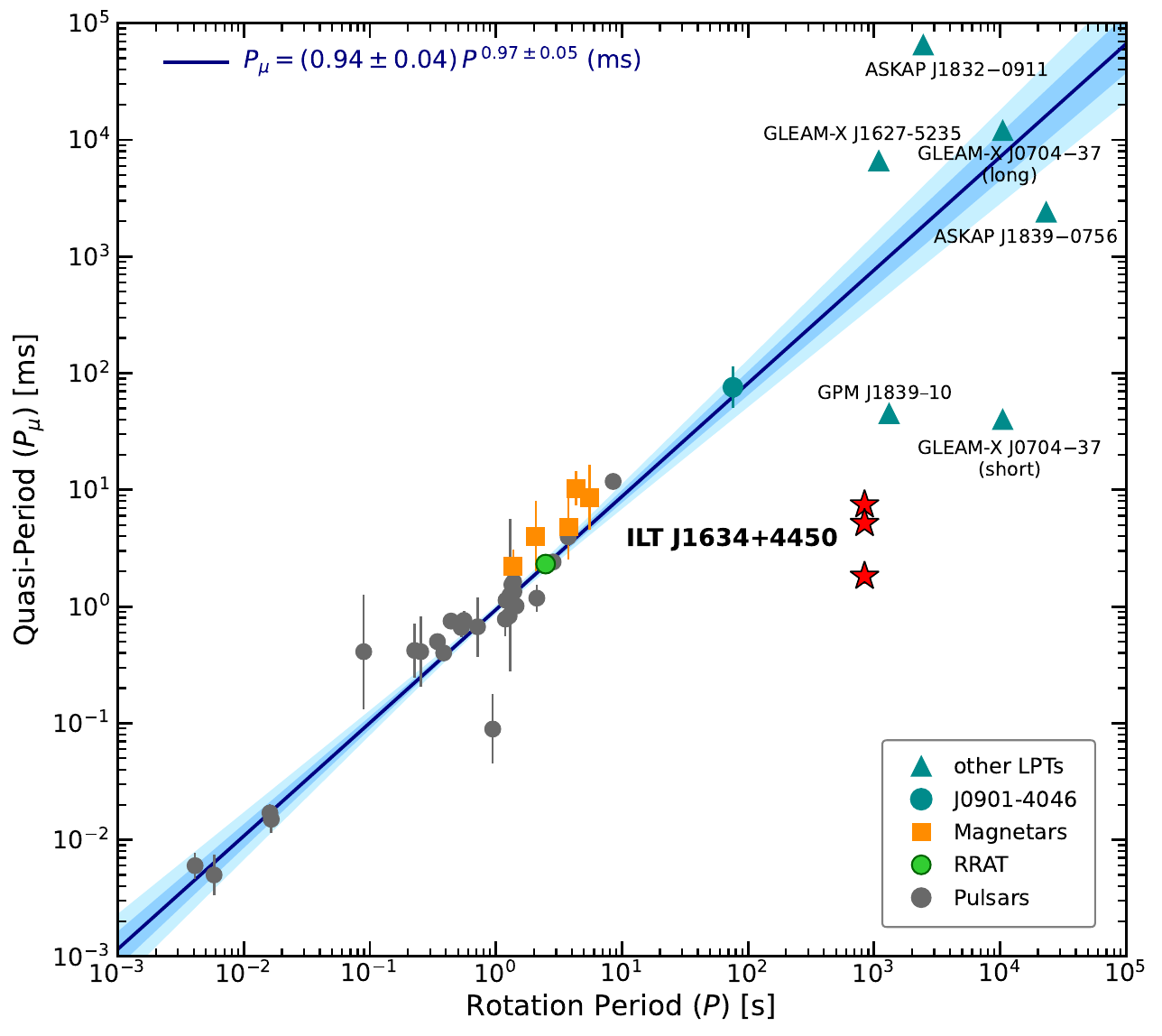}
\caption{\footnotesize  %
    \textbf{Period of the quasi-periodic sub-structure as a function of rotation period.}
Each symbol denotes one source: normal and millisecond pulsars (gray circles), magnetars (orange squares), the rotating radio transient J1918$-$0449 (green diamond), the long-period radio pulsar PSR J0901$-$4046 (purple circle), GLEAM-X
J162759.5$-$523504.3 (red triangle) and the newly identified long-period source  J1634  (red star). Vertical bars span the geometric standard-deviation interval of the measured sub-structure periods. The black solid line denotes the best-fit relationship, $P_{\mu} = (0.94 \pm 0.04)~P^{~0.97 \pm 0.05}$~ms \cite{Kramer2024NatAs...8..230K}. The dark and light blue shaded regions represent the $1\sigma$ and $2\sigma$ confidence bands, respectively, obtained by propagating the uncertainties in the amplitude and exponent. The data are from ref\cite{Kramer2024NatAs...8..230K,WangT2026MNRAS.tmp.1565W,Hurley-Walker2023Natur.619..487H,Hurley-Walker2024ApJ...976L..21H,Lee2025NatAs...9..393L,Horvth2026arXiv260911068H}.
}
\label{fig:APO-alls}
\end{figure}

\section{Quasi-periodic microstructure } 

Bright pulses from J1634 exhibit quasi-periodic sub-pulse structure.
\EXTFIG{fig:AllQPO} shows the distribution of the sub-structure quasi-periods separates into three components. 
We divided the 1254 quasi-periods into three ranges:
$P_\mu < 1~\rm{ms}$, $1~\rm{ms} \le P_\mu \le 3.5~\rm{ms}$, and
$P_\mu > 3.5~\rm{ms}$.
The corresponding geometric means are $\rm{GM} = 0.75~\rm{ms}$, $1.8~\rm{ms}$, and $5.2~\rm{ms}$, with geometric standard deviations
$\rm{GSTD} = 1.1$, $1.2$, and $1.1$, respectively.
The quasi-period varies across phase windows within a single pulse, as shown by the examples from each of the three quasi-period ranges in \EXTFIG{fig:Examp-subpulse}. It also varies from pulse to pulse.
\EXTFIG{fig:APO-alls} shows the quasi-periods of the three sub-pulse components of  J1634  observed by FAST as a function of the rotation period of the radio sources.
All three values are well below the values predicted by the empirical $P_\mu-P$ relation\cite{Kramer2024NatAs...8..230K} and are shorter than those of the other LPTs shown.

In canonical pulsars, the quasi-periods span roughly an order of magnitude within a given source and can change on time-scales as short as the sub-pulse separation \cite{CordesWeisbergHankins1990AJ....100.1882C}.
Radio magnetars likewise show narrow, source-specific and occasionally double-peaked distributions of quasi-periods \cite{Kramer2024NatAs...8..230K}.
The same behaviour extends to the slowest radio NSs.
In the 76~s pulsar PSR~J0901$-$4046, the measured quasi-periods range from 9.6 to 338~ms, two or more occasionally co-exist within a single rotation, some of them harmonically related, and the sub-pulse width is exactly half of the quasi-period, as in ordinary pulsars \cite{Caleb2022NatAs...6..828C,Cordes1979AuJPh..32....9C}.

Among other LPTs, GLEAM-X~J0704-37 exhibits radio quasi-periodicity on timescales of $\sim12 \ \rm s$ and $\sim40 \ \rm ms$ \cite{Hurley-Walker2024ApJ...976L..21H}.
The quasi-periods measured with FAST in J1634 are substantially shorter and vary both within individual pulses and from pulse to pulse.
Such variability is also seen in the quasi-periodic microstructure of radio-emitting NSs \cite{Kramer2024NatAs...8..230K}.

\begin{figure}[tb!]
\centering
\includegraphics[width=0.7\textwidth]{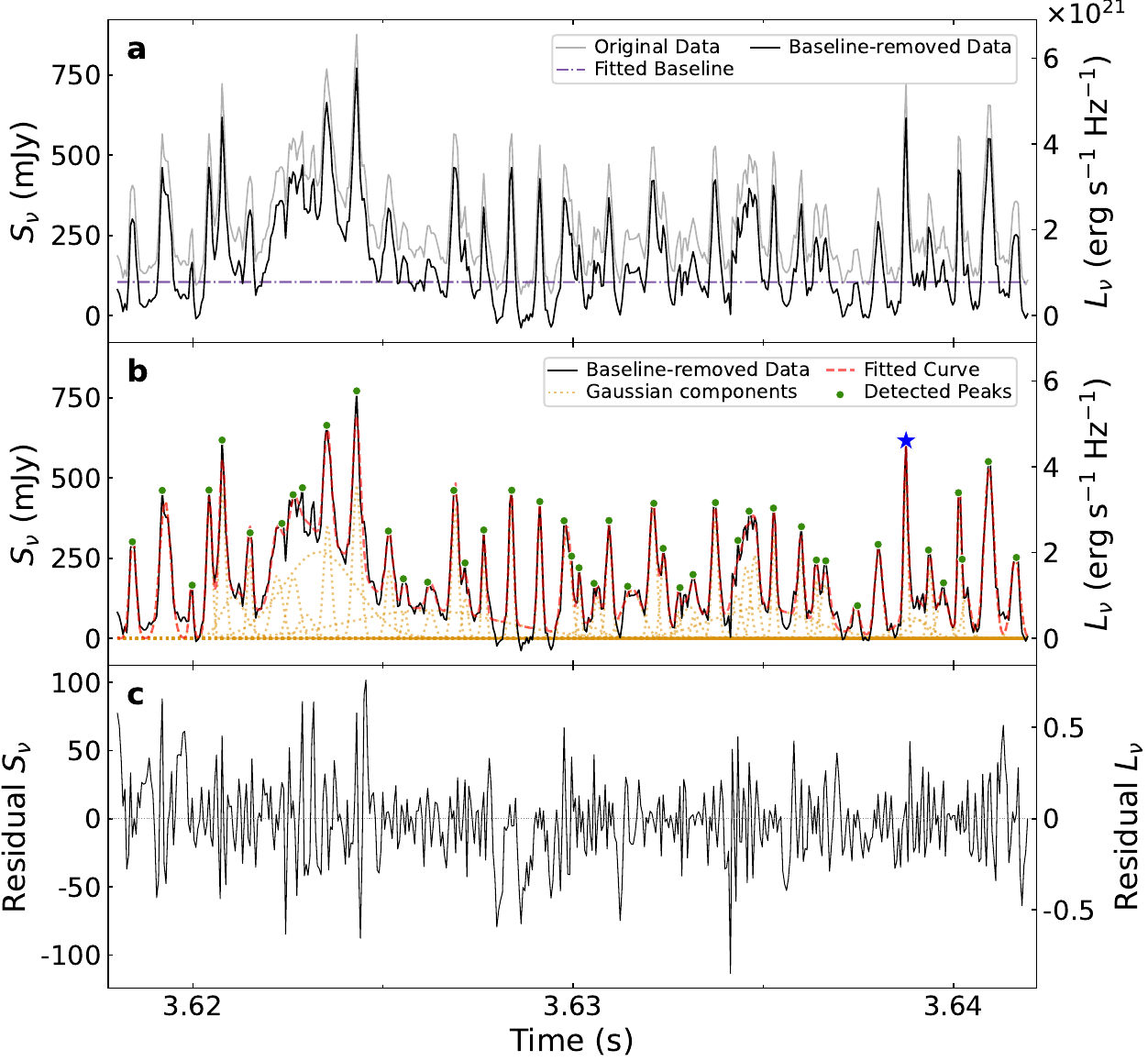}
\caption{\footnotesize {\bf Multi-Gaussian fitting to subpulses for the NO.4 pulse detected by FAST on 23 September 2025.}
Subpanel (\textbf{a}): The original observed pulse profile (grey) together with the corresponding baseline (purple dot-dashed) and the baseline-removed ``residual'' profile (black). 
Subpanel (\textbf{b}): Multi-Gaussian fitting to the baseline-removed profile (black), with peaks marked by dots. Individual Gaussian components are shown as yellow dotted curves and their superposition as the fitted curve (red dashed). The pentagram marks the narrowest subpulse with the Gaussian component width of $0.12\pm0.01$~ms.
Subpanel (\textbf{c}): Residuals of the multi-Gaussian fitting.
}
\label{fig:subpulse-fit-demo}
\end{figure}

\begin{figure}[tb!]
\centering
\includegraphics[width=0.7\textwidth]{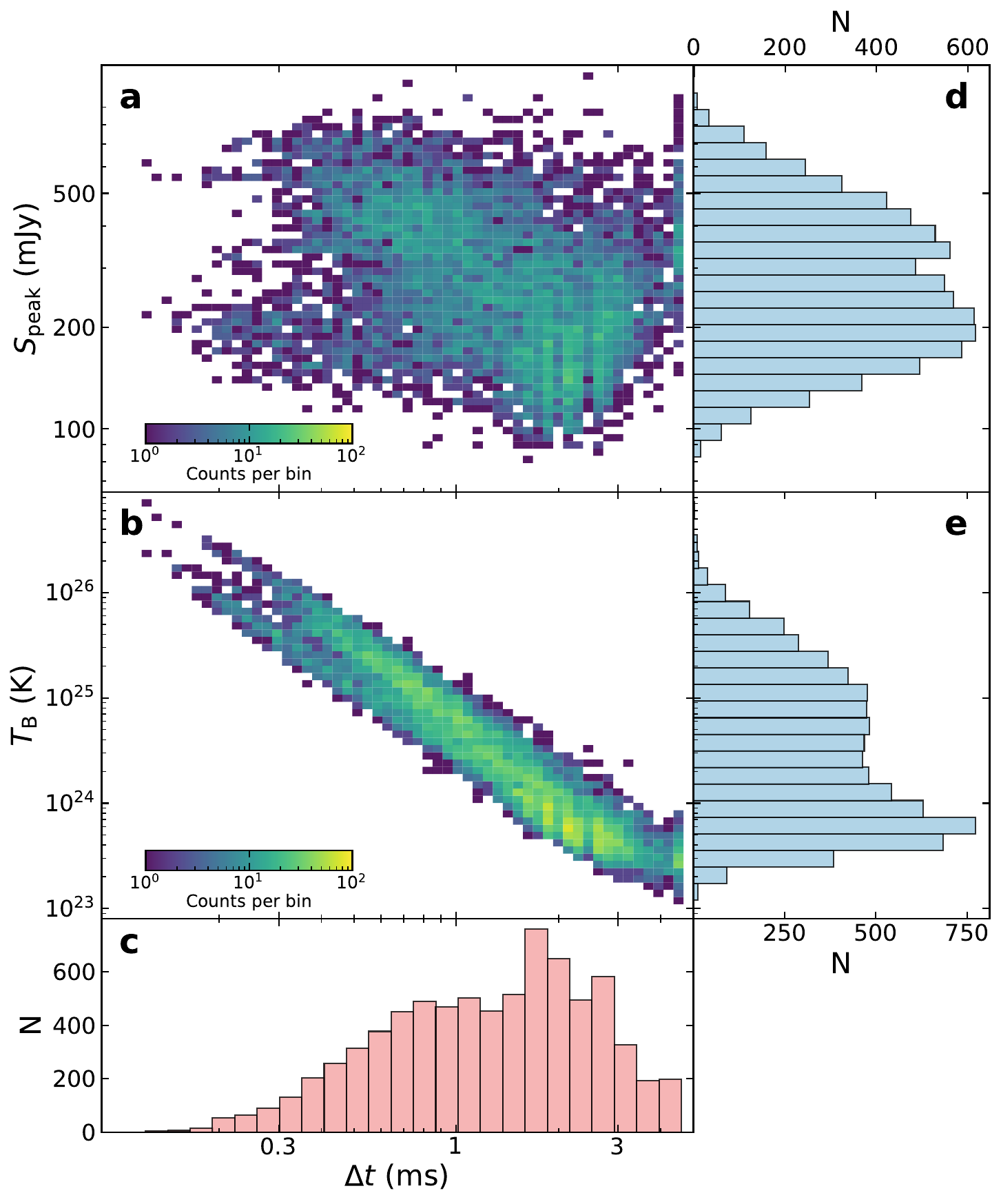}
\caption{\footnotesize
    \textbf{Parameter distribution for high-quality subpulses from J1634.}
Subpanel ({\bf a}): Two-dimensional distribution of peak flux density $S_{\nu}$ (in mJy) and pulse width $\Delta t$ (in ms), with colors coded for number density in the parameter space;
Subpanel ({\bf b}): Two-dimensional distribution of brightness temperature $T_{\rm B}$ against pulse width $\Delta t$, with colors coded for number density in the parameter space;
Subpanel ({\bf c}): Number distribution of subpulse widths ($\Delta t$);
Subpanel ({\bf d}): Number distribution of peak flux densities $S_{\nu}$;
Subpanel ({\bf e}): Number distribution of brightness temperatures $T_{\rm B}$.
}
\label{fig:dis4subpulse}
\end{figure}

\section{Luminosity and Brightness Temperature of Subpulses}

To characterize fine temporal substructures within the FAST-detected J1634 pulses, we analyzed the dedispersed pulse profiles at the original time resolution of \(49.152~\mu\mathrm{s}\). Each profile was divided into contiguous \(100~\mathrm{ms}\) segments. Within each segment, we took the slow intensity variations as the ``baseline'' $S_{\rm b}$,  estimated it using an iterative asymmetrically reweighted penalized least-squares (\textsc{Ia        rPLS}) algorithm \cite{YeJianfeng2020}, and then subtracted it from the high-resolution profile. We then identified emission peaks in the residual profile using a peak-search algorithm with a signal-to-noise ratio threshold of \(\mathrm{S/N}_{\rm peak}>5\). These 
peaks were modeled through multi-component Gaussian fitting. 
We recorded the peak amplitude ($S_{\rm A}$), Gaussian sigma, centroid position, and local baseline level ($S_{\rm b}$) at the component center. The absolute peak flux density of a Gaussian component is then $S_{\rm peak}=S_{\rm A}+S_{\rm b}$.
To suppress false peak detections of subpulses caused by noise fluctuations, we clustered and merged the fitted Gaussian components. These components with fitted widths smaller than the effective instrumental resolution were rejected. For overlapping detections corresponding to the same physical pulse structure, only the statistically most significant component was retained. We obtained a final sample of 7599 sub-pulses from 20 FAST-detected pulses with Gaussian-fitted peaks of \(\mathrm{S/N}_{\rm peak,fitted}>10\), ensuring a robust sample minimally affected by baseline fluctuations or noise-induced false detections. 

We adopted the full width at half maximum (FWHM) of each retained Gaussian subpulse as the characteristic sub-pulse duration, \(\Delta t\). The peak spectral luminosity of each substructure is then calculated as
\begin{equation}
L_\nu = 4\pi D^2 S_{\rm peak},
\end{equation}
and the brightness temperature is
\begin{equation}
T_{\rm  B} = \frac{D^2~S_{\rm peak}}{2~k_{\rm B}~\nu^2~\Delta t^2} ~
\label{eq:Tb}
\end{equation}
where $D$ is the source distance, $S_{\rm peak}$ is the peak flux density of the Gaussian component, $\nu = 1.25$~GHz is the observing central frequency, $k_{\rm B}$ is the Boltzmann constant, and $\Delta t$ is the characteristic sub-pulse duration. Given the estimated distances of 2.0 or 3.0~kpc from the electron density models \cite{YMW16, NE2025}, we adopt a fiducial distance of $D = 2.5~\rm{kpc}$. 

\EXTFIG{fig:dis4subpulse} shows the distributions of width and brightness temperature of the 7599 subpulses, with widths from $0.12~\mathrm{ms}$ to $4~\mathrm{ms}$ and the flux densities from 80~mJy to 950~mJy. The narrowest subpulse has the width of $\Delta t=0.12\pm0.01~\mathrm{ms}$ and $S_{\rm peak} = 631\rm~mJy$, as shown in \EXTFIG{fig:subpulse-fit-demo}, and its corresponding $L_\nu = 4.7\times10^{26} \rm~erg~s^{-1}~Hz^{-1}$. 
Considering the transverse size of the emission region should be smaller than $R \lesssim c \Delta t \sim 3.6\times10^6\rm~cm$, comparable to the NS radius 
($\sim10^{6}$~cm), but much smaller than the WD radius ($\sim10^{8}$--$10^{9}$~cm). For all these pulses, the calculated sub-pulse brightness temperatures range from $10^{23} $ to $ 10^{26}$~K. 

\FIG{fig:nuW-vs-Lnu} shows the distribution of these 7599 sub-structures in the $\nu\Delta t$--$L_\nu$ space. The red shaded region denotes the 3$\sigma$ confidence region of a two-dimensional Gaussian fit, with a center of $\log_{10}(\nu\Delta t/{\rm GHz~s}) = -2.81 \pm 0.92$ and $\log_{10}(L_\nu/{\rm erg~s^{-1}~Hz^{-1}}) = 21.30 \pm 0.64$. Their inferred luminosities overlap with those of single pulses from pulsars, magnetars and other neutron stars, indicating that the source occupies the same region as these populations.

\section{Timing}

A secondary 4206-s (or 2103-s) modulation of the pulse arrival pattern was previously reported from CHIME and LOFAR observations and interpreted as a 5:2 or 5:3 spin--orbit resonance \cite{BlootS2025AandA699A341B,DongF2025ApJ...988L..29D}. 
During $\sim$10~h of FAST observations, we detected 20 pulses and found a single periodicity 841.24595~s, with no evidence for this modulation.

For timing analysis, each pulse detected by FAST is first dedispersed to a reference frequency of 1500.0~MHz using the best-fit dispersion measure derived above. 
To improve the signal-to-noise ratio while preserving the intrinsic pulse morphology, the time series is downsampled by a factor of 256 from the native sampling interval of $49.152~\mu$s, resulting in an effective time resolution of $\sim12.58$~ms. The resulting pulse profiles were further smoothed using a Gaussian kernel with a standard deviation of $0.2$~s to suppress short-timescale fluctuations unrelated to the broad pulse envelope.

\begin{table*}[tb!]
  \caption{Parameters of  J1634 .}
  \label{tab:timingresults}
  \scriptsize
  \centering
  \begin{tabular}{lr}
    \hline
    \hline
    \multicolumn{2}{c}{Basic Parameters and Model Details} \\
    \hline
    R.A.  (hh:mm:ss)                         & $\rm 16^h34^m29.96^s$         \\ 
    Decl. (dd:mm:ss)                         & $\rm +44^{\circ}50^\prime13.5^{\prime\prime}$ \\
    Spin frequency, $f$ (Hz)                 & 0.001188713081(17)              \\
    Spin frequency derivative, $\dot{f}$ ($\rm Hz~s^{-1}$)  & 1.276(27)$\times 10^{-17}$       \\
    Dispersion measure, DM ($\rm pc~cm^{-3}$)  & 25.11(21)            \\
    PEPOCH (MJD)                               & 60366                \\
    Units                                      & TDB                  \\
    Solar system ephemeris                     & DE440                \\
    Time ephemeris                             & IF99                 \\
    CLOCK                                      & TT(TAI)              \\
    \hline
    \multicolumn{2}{c}{Timing Derived Parameter}  \\
    \hline
    Spin period, $P$ (s)                              & 841.245942(12)         \\
    Spin period derivative, $\dot{P}$ ($\rm s~s^{-1}$)   & -8.29(19)$\times 10^{-12}$       \\ 
    RMS residual (s)                        & 4.72        \\
    RMS residual (phase)                    & 0.0056      \\
    \hline
    \multicolumn{2}{c}{Intensity and Polarization Parameter}  \\
    \hline
    Average Fluence (Jy ms)                 & 266(53)     \\
    Average linear fraction, L/I (\%)                        & 0(3)        \\
    Average circular fraction, V/I (\%)                        & -93(3)       \\
    Average absolute circular fraction, |V|/I (\%)                      & 93(3)       \\
    Average total polarization fraction, P/I (\%)                        & 93(3)       \\
    \hline
  \end{tabular}
\end{table*}

\begin{figure}[tb!]
\centering
\includegraphics[width=0.6\textwidth]{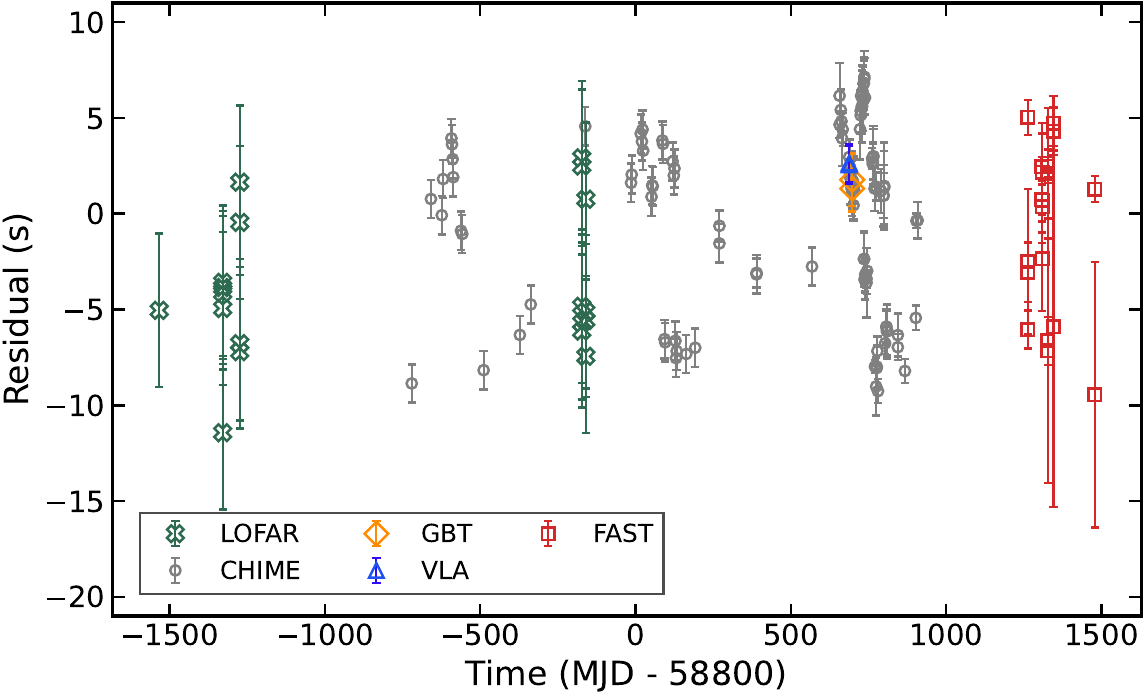}
\caption{\footnotesize {\bf Timing residuals of  J1634 .}
The FAST pulse arrival times derived in this work were combined with previously reported LOFAR \cite{BlootS2025AandA699A341B}, CHIME, GBT and VLA measurements \protect\cite{DongF2025ApJ...988L..29D}, fitting only the spin frequency and frequency derivative. 
Residuals are shown relative to the timing model listed in \EXTTAB{tab:timingresults}.}
\label{fig:timing}
\end{figure}

We defined the pulse time-of-arrival (TOA) as the peak of the smoothed intensity profile. 
The uncertainty of each TOA is estimated from the full width at half maximum (FWHM) of the corresponding smoothed pulse profile. In addition to the FAST detections presented here, we incorporated previously reported pulse arrival times and ephemeris parameters from LOFAR and CHIME observations \cite{BlootS2025AandA699A341B,DongF2025ApJ...988L..29D}.

Timing analysis is performed using \textsc{TEMPO2} \cite{HobbsG2006MNRAS.369..655H}. 
Only the spin frequency $f$ and frequency derivative $\dot{f}$ were allowed to vary during the fit, while the sky position and dispersion measure were fixed. The resulting timing solution is $f=0.001188713081(17)$~Hz, $\dot f=1.276(27)\times10^{-17}$~Hz~s$^{-1}$, corresponding to $P=841.245942(12) $~s and $\dot P=-8.29(19)\times10^{-12}$~s~s$^{-1}$, with an RMS residual of 4.72~s.
The updated timing solution is presented in \EXTTAB{tab:timingresults}
The post-fit timing residuals are shown in \EXTFIG{fig:timing}.

\subsection{Constraints on an orbital interpretation of the 841 s period}

We first consider whether the observed 841 s periodicity could instead correspond to the orbital period of a neutron star with a low-mass stellar companion. 
Such an interpretation is strongly constrained by the Roche limit of the companion \cite{Qu&Zhang2026}.
The Roche-limit orbital period is $\sim44 \ \rm min$ for a canonical $1.4M_\odot$ NS with a representative $0.2M_\odot$ low-mass main-sequence companion. 
By contrast, the observed period of J1634  is only 841 s, well below this limit. 
Thus an 841~s orbit would place a low-mass stellar companion within its Roche limit, leading to tidal disruption. 
We therefore conclude that the 841 s periodicity cannot plausibly represent the orbital period of an NS + low-mass main-sequence binary.

\subsection{Negative $\dot{P}$ may be caused by accretion-driven spin-up}

The observed negative period derivative could be explained by accretion-driven spin-up of the NS. 
Whether accretion spins the compact object up or down depends on the relative locations of the Alfv\'en radius $R_{\rm A}$ and the corotating radius $R_{\rm co}$. 
For a magnetized WD, $R_{\rm A}$ is generally larger than $R_{\rm co}$ at the low mass-transfer rates relevant to this system, placing the star in the propeller regime and making accretion-driven spin-up difficult. 
By contrast, a magnetized NS can satisfy $R_{\rm A}<R_{\rm co}$, allowing the accreting material to transfer angular momentum to the NS.
The resulting spin-up rate can be estimated as \cite{Qu&Zhang2026}
\begin{equation}
\begin{aligned}
\dot P_{\rm NS}\sim {}&
-8\times10^{-12}\ {\rm s~s^{-1}}
\left(\frac{B_{\rm NS}}{10^{11}\ {\rm G}}\right)^{2/7}
\left(\frac{R_{\rm NS}}{10^{6}\ {\rm cm}}\right)^{-8/7} \\
&\times
\left(\frac{M_{\rm NS}}{1.4M_\odot}\right)^{-4/7}
\left(\frac{\dot M}{1.3\times10^{-15}M_\odot~{\rm yr}^{-1}}\right)^{6/7}
\left(\frac{P_{\rm NS}}{841 \ {\rm s}}\right)^2 .
\end{aligned}
\end{equation}
Thus an effective accretion rate of only $\dot M\sim10^{-15} \ M_\odot \ {\rm yr}^{-1}$ is sufficient to reproduce the observed negative period derivative. 
Such a low accretion rate does not require significant Roche-lobe overflow and may instead arise from weak or episodic mass transfer from the low-mass companion, providing the required torque while allowing coherent radio emission to be produced during detached phases.

\begin{figure}[tb!]
\centering
\includegraphics[width=0.6\textwidth]{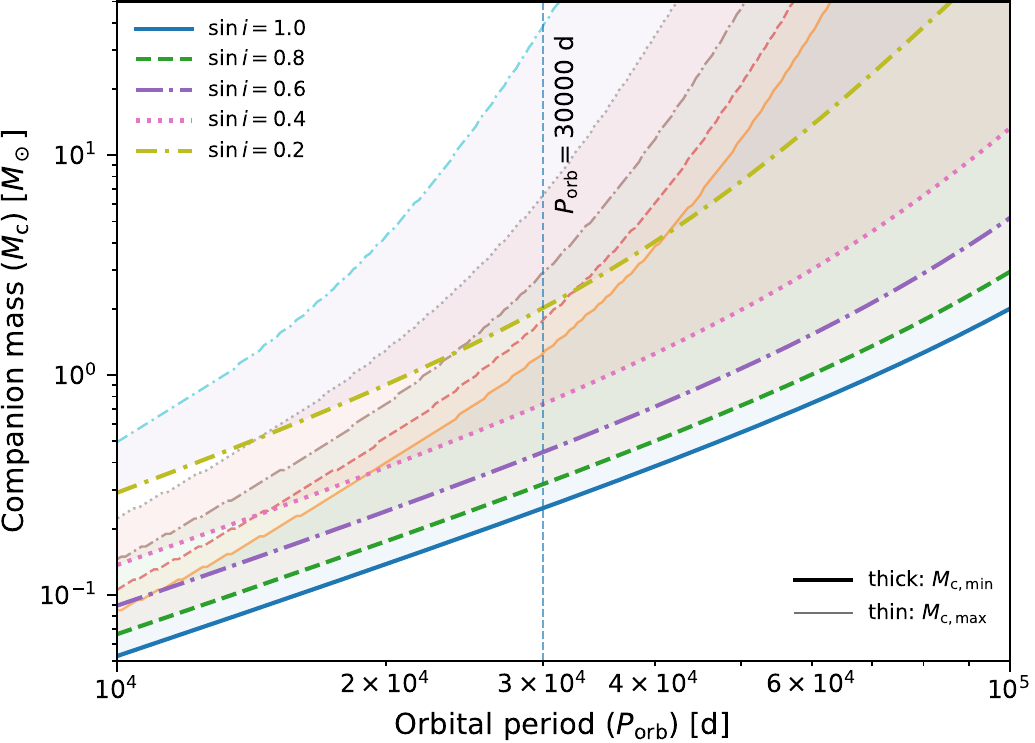}
\caption{\footnotesize 
\textbf{Constraints on a binary interpretation of the negative $\dot{P}$.}
Companion mass $M_{\rm c}$ as a function of orbital period $P_{\rm orb}$ for an assumed source mass of $M_{\rm p}=1.4M_\odot$. Different line styles correspond to different orbital inclinations, parameterized by $\sin i$. The thick curves show the minimum companion mass $M_{\rm c,min}$ required to reproduce the observed line-of-sight acceleration inferred from $\dot{P}$, corresponding to the most favourable orbital phase for producing the measured acceleration. These are lower limits rather than estimates of the actual companion mass. The thinner curves show the upper envelope imposed by the post-fit timing residuals, $M_{\rm c,max}$, obtained after removing the quadratic timing terms over the $\simeq3000$-day timing baseline. The shaded regions between $M_{\rm c,min}$ and $M_{\rm c,max}$ therefore represent companion masses that can simultaneously reproduce the measured negative $\dot{P}$ and remain compatible with the current timing precision. The vertical dashed line marks $P_{\rm orb}=30000$ d.}
\label{fig:PorbMc}
\end{figure}

\subsection{Negative $\dot{P}$ may be caused by orbital acceleration}

The measured negative period derivative could also arise from an apparent acceleration of the source along the line of sight rather than from intrinsic spin-up. The observed line-of-sight acceleration corresponding to the measured $\dot{P}$ is $a_{\rm obs} = -\dot{P}c/P = 2.85(11)\times10^{-6}\ {\rm m~s^{-2}}$.
For a circular orbit, the orbital timing signal can be described by the projected semi-major axis
$x\equiv a_{\rm p}\sin i/c$ and orbital period $P_{\rm orb}$, with the instantaneous line-of-sight acceleration given by
\begin{equation}
a_{\rm los} = c x \left(\frac{2\pi}{P_{\rm orb}}\right)^2
\cos\phi,
\end{equation}
where $i$ is the orbital inclination and $\phi$ is the orbital phase. The measured acceleration therefore requires
\begin{equation}
x \geq x_{\rm min} = \frac{a_{\rm obs}P_{\rm orb}^2} {4\pi^2c} = 1.80 \left(\frac{P_{\rm orb}}{1000~{\rm d}}\right)^2 {\rm lt~s},
\end{equation}
where the minimum is attained when the source is observed near the phase of maximum line-of-sight acceleration. Thus, the measured negative $\dot{P}$ does not select a unique orbit, but instead defines a lower envelope in the $(P_{\rm orb},x)$ plane.

The corresponding constraint on the companion mass follows from the standard binary mass function,
\begin{equation} f(M) = \frac{4\pi^2(c x)^3} {G P_{\rm orb}^2} = \frac{M_{\rm c}^3\sin^3 i} {(M_{\rm p}+M_{\rm c})^2},
\end{equation}
where we adopt $M_{\rm p}=1.4\,M_\odot$. For a given $P_{\rm orb}$ and inclination, the minimum companion mass, $M_{\rm c,min}$, is obtained by setting $x=x_{\rm min}$, corresponding to the most favourable orbital phase for producing the observed acceleration. Importantly, $M_{\rm c,min}$ is a lower limit set by the measured $\dot{P}$, rather than an estimate of the actual companion mass. The resulting lower limits are shown by the thick curves in Figure~\ref{fig:PorbMc}. For example, at $P_{\rm orb}=30000$ d, $M_{\rm c,min}\simeq0.25\,M_\odot$ for an edge-on orbit ($\sin i=1$), increasing to $0.32$, $0.45$, $0.74$, and $2.02~M_\odot$ for $\sin i=0.8$, $0.6$, $0.4$, and $0.2$, respectively.

The timing residuals then impose an independent upper bound on the companion mass. The orbital contribution to the pulse arrival time is
\begin{equation}
\Delta t_{\rm orb} = x\sin\left(\frac{2\pi t}{P_{\rm orb}}+\phi\right).
\end{equation}
When the orbital period is long compared with the timing baseline, the orbital signal is well approximated by a low-order polynomial. Its constant, linear, and quadratic terms are absorbed into the fitted pulse phase, spin frequency, and $\dot f$, leaving the higher-order curvature as the observable signature of the orbit. We therefore evaluated trial orbital signals over the $\sim3000$-day timing baseline, refitted the quadratic timing model, and compared the remaining orbital residual with the observed post-fit RMS of 4.72 s. For each $P_{\rm orb}$, this procedure defines an upper envelope, $M_{\rm c,max}(P_{\rm orb},\sin i)$, above which the orbital curvature would exceed the current timing precision. The mass interval
\begin{equation}
M_{\rm c,min}(P_{\rm orb},\sin i) \leq M_{\rm c} \leq M_{\rm c,max}(P_{\rm orb},\sin i).
\end{equation}
Therefore, it represents the range of companion masses that remains compatible with both the observed negative $\dot{P}$ and the current timing residuals (\EXTFIG{fig:PorbMc}).

%

\clearpage

\section*{Data availability}

The FAST observations are conducted by the FAST FRB key science project, and the data can be obtained from the FAST data center.

\section*{Code availability}

Data analysis is performed using publicly available astronomy and scientific-computing software packages, including \textsc{Astropy}, \textsc{DSPSR}, \textsc{lmfit}, \textsc{PSRCHIVE}, \textsc{pybaselines}, \textsc{RM-Tools}, \textsc{SciPy} and \textsc{Tempo2}. 










\footnotesize

\begin{addendum}

\item 
This work made use of the data from FAST (Five-hundred-meter Aperture Spherical radio Telescope) (https://cstr.cn/31116.02.FAST).  FAST is a Chinese national mega-science facility, operated by the National Astronomical Observatories of the Chinese Academy of Sciences.
D.J.Z. is supported by the National Natural Science Foundation of China (NSFC, grant No. 12403059). 
Y.H.Q. is supported by the Research Council of Finland Centre of Excellence in Neutron-Star Physics (project 374063).
S.Q.Z. and R.L. are supported by the NSFC (Grant No. 12303042) and the Guangdong Provincial Natural Science Foundation (Grant No.\,2026A1515030042). 
J.R.N. is supported by NSFC grant No. 12503055 and the Research Talent Hub for ITF project (RTH-ITF, Project No. PiH/296/26GS) from the Innovation Technology Commission of Hong Kong SAR.
Q.W. is supported by NSFC grant No. 12503050. 
Y.F. is supported by NSFC grant No. 12522305.
P.W. acknowledges support from the CAS Youth Interdisciplinary Team, the Youth Innovation Promotion Association CAS (id. 2021055).
Project Supported by the Specialized Research Fund for State Key Laboratory of Radio Astronomy and Technology.

\item[Author Contributions] 
D.J.Z. mainly processed the data and drafted the paper.
Y.H.Q. contributed to the theoretical parts of the draft.
H.X., S.Q.Z., and Y.K.Z. showed the initial results of FAST observations. 
J.R.N. closely discussed the results and organized FAST observations. 
J.L.H. first proposed this project and finalized the paper.
B.Z. and W.W.Z. managed the project, coordinated the regular monitoring program through the FAST FRB Key Science Project, contributed to data interpretation, and revised the paper.
R.L. contributed to the science discussion and draft revision.
N.N.C. contributed to the narrow pulse analysis.
Z.L.Y. contributed to the binary star system analysis.
J.X. contributed to the ionospheric RM analysis.
T.W. contributed to the quasi-periodic analysis.
F.Y.W. contributed to the scientific discussion.
W.Y.W. contributed to polarization analysis.
Q.W. contributed to data processing.
Y.F. contributed to polarization analysis.
D.L. contributed to scientific discussion and observation planning.
Y.L. and X.H.L. contributed to scientific discussion.
C.W. contributed to polarization analysis.
P.W. contributed to scientific discussion.
W.Y. contributed to scientific discussion and draft revision.
S.B.Z. contributed to scientific discussion.
Y.C.Z. contributed to scientific discussion and draft revision.
J.H.F., J.Y.H., C.Y.X., and D.K.Z. contributed to data processing.
All authors discussed the results and commented on the manuscript.

\item[Competing Interests] 
The authors declare no competing interests.


\end{addendum}

\noindent {\bf References} \\

\vspace{0.2cm}

\bibliographystyle{naturemag}
\bibliography{ref}

\end{document}